%% file: main.tex
\pdfoutput=1
\documentclass[conference]{IEEEtran}
\IEEEoverridecommandlockouts

\usepackage{cite}
\usepackage{amsmath,amssymb}
\usepackage{graphicx}
\usepackage[hyphens]{url}
\usepackage{booktabs}
\usepackage{multirow}
\usepackage{xspace}

\usepackage{enumitem}
\usepackage{xcolor}
\usepackage{tikz}
\usepackage{pgfplots}
\pgfplotsset{compat=1.17}
\usepackage{tabularx}
\usepackage{array}
\usetikzlibrary{shapes,arrows,positioning,calc,arrows.meta,patterns}

\setlist{nosep,leftmargin=1em}
\newtheorem{definition}{Definition}
\newcolumntype{P}[1]{>{\raggedright\arraybackslash}p{#1}}
\newcolumntype{Y}{>{\raggedright\arraybackslash}X}

\newcommand{\system}[1]{\textsc{#1}\xspace}
\newcommand{\cryptdb}{\system{CryptDB}}
\newcommand{\scql}{\system{SecretFlow-SCQL}}
\newcommand{\hethreedb}{\system{HE3DB}}

\newcommand{\cpad}{IND-CPA\textsuperscript{D}\xspace}
\newcommand{\fullc}{\tikz[baseline=-0.6ex]\fill (0,0) circle (0.6ex);}
\newcommand{\emptyc}{\tikz[baseline=-0.6ex]\draw[line width=0.5pt] (0,0) circle (0.6ex);}
\newcommand{\halfc}{\tikz[baseline=-0.6ex]{\fill (0,0.6ex) arc (90:270:0.6ex) -- cycle; \draw[line width=0.5pt] (0,0) circle (0.6ex);}}
\newcommand{\tq}{t_{Q}}
\newcommand{\advN}{\textsf{N}\xspace}
\newcommand{\advS}{\textsf{S}\xspace}
\newcommand{\advP}{\textsf{P}\xspace}
\newcommand{\advB}{\textsf{B}\xspace}
\newcommand{\tierP}{\textsf{pub}\xspace}
\newcommand{\tierS}{\textsf{short}\xspace}
\newcommand{\tierL}{\textsf{long}\xspace}

\newcommand{\keypoint}[2]{%
  \par\smallskip
  \noindent\colorbox{gray!15}{\parbox{\dimexpr\columnwidth-2\fboxsep}{\small\textbf{#1} #2}}%
  \par\smallskip
}
\newcommand{\vision}[1]{%
  \par\smallskip
  \noindent\colorbox{gray!15}{\parbox{\dimexpr\columnwidth-2\fboxsep}{\small #1}}%
  \par\smallskip
}

\begin{document}

\title{Post-Quantum Encrypted Databases: The Case for Horizon-Partitioned Secure Data Management}

\author{%
\IEEEauthorblockN{%
Shufan Zhang\textsuperscript{1,*},
Vishal Chakraborty\textsuperscript{2,*,\dag},
Xi He\textsuperscript{1},
Ashish Kundu\textsuperscript{4},\\
Ramana Kompella\textsuperscript{4},
Sharad Mehrotra\textsuperscript{3},
Nalini Venkatasubramanian\textsuperscript{3}}
\IEEEauthorblockA{%
\textsuperscript{1}University of Waterloo, Canada\quad
\textsuperscript{2}Hasso Plattner Institute, Germany\quad\\
\textsuperscript{3}University of California, Irvine, USA\quad
\textsuperscript{4}Cisco Research, USA%
}%
}

\maketitle

\begingroup
\renewcommand\thefootnote{}
\footnotetext{\textsuperscript{*}Co-first authors.\quad\textsuperscript{\dag}Work initiated as an intern at Cisco Research.}
\endgroup

\begin{abstract}
Quantum computers threaten encrypted databases long before they exist.
Ciphertexts, transcripts, and backups harvested today become readable once factoring and discrete logarithms fall, and databases keep them for decades.
Attacking a deployed private join-and-aggregate protocol designed to reveal one number, with the quantum steps simulated, we recover every record one hospital contributed.
Measuring what post-quantum protection costs, we find that symmetric systems change little, that systems in which one party holds every key can compute faster but move more bytes, and that per-item public-key operations cost far more, while Diffie--Hellman private joins must be redesigned.
Databases will therefore run mixed deployments for years, in which classically protected data reveals, across attributes and versions, what post-quantum schemes protect.
We argue that databases must start migrating now.
Owners declare how long each item must stay secret, and the system carries that horizon through derived data and versions and migrates protection at least cost.
We formulate this as horizon-partitioned secure data management, define horizon security and cross-version security, and lay out the open questions of migration.
\end{abstract}

\section{Introduction}
\label{sec:intro}

Quantum computers threaten encrypted databases long before they exist.
An adversary can record ciphertexts, protocol transcripts, and backups today and decrypt them once a large quantum computer running Shor's algorithm~\cite{shor1994algorithms} is built, a strategy known as \emph{harvest now, decrypt later} (HNDL).
Databases are unusually exposed to it.
Records are retained for decades, the same sensitive data is processed again and again, and every query leaves artifacts (intermediate results, transcripts, logs, materialized views) that outlive the session that produced them.

Querying encrypted data that the server itself cannot read has been an active area of database research for over two decades, and its techniques explore trade-offs between security and performance, leakage, or trust~\cite{fuller2017sok,mehrotra2020panda}.
Property-preserving encryption runs rich SQL at near-native speed but leaks enough for inference attacks to recover plaintext~\cite{hacigumus2002executing,boldyreva2009ope,naveed2015inference,grubbs2017leakage,kellaris2016generic}.
Multi-party computation (MPC) and secret sharing give strong guarantees at the price of communication and a non-collusion assumption~\cite{bater2017smcql,fang2024scql,liagouris2023secrecy,gupta2019obscure}.
Trusted execution environments (TEEs) process plaintext at hardware speed but leak through access patterns and side channels and require trust in a hardware vendor~\cite{priebe2018enclavedb,zheng2017opaque,murdock2020plundervolt,vanschaik2021cacheout}.
Fully homomorphic encryption (FHE) leaks least and costs most~\cite{bian2023he3db,zhang2024arcedb}.
Deployed and proposed systems therefore combine several, matching each to the data and operators it suits~\cite{mehrotra2020panda,oktay2017secure,zhang2024secure,zhang2025towards}.
Most of these designs rest somewhere on factoring or discrete logarithms, in key exchange, key wrapping, homomorphic encryption, or attestation.
Running an HNDL attack on a deployed private join-and-aggregate protocol~\cite{ion2020deploying,googlepjc_repo}, with the two quantum steps simulated, we recovered all 300 of one hospital's records from a session where only 100 patients matched, although the protocol was designed to tell the other hospital one number.

NIST standardized the lattice-based ML-KEM and ML-DSA in 2024~\cite{nist2024fips203,nist2024fips204}, and its final transition plan deprecates every quantum-vulnerable public-key algorithm after 2030 and disallows them after 2035~\cite{nist2026ir8547}.
The networking community has led the transition, and key exchange moved first because HNDL puts recorded traffic at risk today.
Hybrid key exchange that pairs X25519 with ML-KEM is now the default in all major browsers, in OpenSSL and Go, in Apple's operating systems~\cite{cloudflare2025pq,apple_pq}, and in OpenSSH~\cite{openssh_pq}, and by late 2025 it protected most human-initiated traffic to Cloudflare~\cite{cloudflare2025pq}.
Signatures, which need only be replaced before quantum computers arrive, lag behind.
Post-quantum certificates add kilobytes to every handshake, none is yet in public use~\cite{cloudflare2025pq}, and browser vendors are redesigning how certificates are issued before deploying them~\cite{google2026mtc}.

Database vendors have started at the transport layer.
Oracle, for example, now offers ML-KEM and hybrid key exchange for client connections~\cite{oracle2026pqc}.
But the standards cover key establishment and signatures only.
The public-key machinery \emph{inside} query operators, such as additively homomorphic encryption for aggregation and Diffie--Hellman blinding for private joins, has no standardized post-quantum counterpart yet.

The natural response is to replace each quantum-vulnerable primitive with a post-quantum one and pay the price.
Post-quantum ciphertexts, keys, and signatures take kilobytes or more where classical ones take tens to hundreds of bytes, and post-quantum schemes lack some of the algebraic structure, such as commuting exponentiation, that classical operators are built on.
We ask how large that price is and where it falls, measuring computation time, stored bytes, and bytes transferred for cryptographic primitives, database operators, TPC-H queries, and use cases in which no single party may hold every key.
(O1)~\textbf{Systems built on symmetric cryptography change little}, but must still migrate how keys reach them, through the handshake and the master keys that wrap their data keys, where ML-KEM costs about as much time as today's schemes and 4--36$\times$ the bytes.
(O2)~\textbf{Where one party holds every key, post-quantum protection can compute faster but moves more bytes}, and over a 100\,Mbps link one lattice plan takes 140\,s for a query that the classical plan answers in 11\,s.
(O3)~\textbf{It is far more expensive where public-key operations are per data item}, as writers that may hold only a public key send up to $6{,}300\times$ more bytes per reading and a table whose tuples third parties must verify grows 12--$22\times$ with ML-DSA.
(O4)~\textbf{Some operators have no post-quantum counterpart}, such as private joins built on commuting Diffie--Hellman blinding, and must be redesigned.
(O5)~\textbf{The substitutes that exist are not drop-in}, since they change an operator's cost shape, what is safe to release, and the physical design.

Systems should therefore replace classical protection wherever post-quantum protection is as safe and costs no more, and will run mixed deployments of classical and post-quantum protection everywhere else for years, alongside the other techniques they already combine.
Not every item needs the post-quantum path, because data differ in how long they must stay secret, and only data whose secrecy must outlast Q-day, the day a quantum computer first breaks factoring and discrete logarithms at practical sizes, is at risk.

A single hospital spans this range.
Its bed assignments matter for days and the arm assignments of a blinded trial until it is unblinded, typically several years later, while diagnoses stay protected for the patient's life and 50 years after death~\cite{hhs_decedents}, and genomes, which also describe a patient's relatives, indefinitely~\cite{erlich2014routes}.
Other domains are similar, as patent applications stay secret for 18 months until publication~\cite{uspto_mpep1120} and individual census responses for 72 years~\cite{census72}.
The cutoff for classical protection is the time remaining to Q-day, so it shrinks every year and moves whenever estimates of Q-day move, which is Mosca's inequality~\cite{mosca2018cybersecurity} applied item by item.
For example, a trial that unblinds in four years can keep classical protection if Q-day is estimated to be five years away, and must migrate if the estimate drops to three.
Choosing what takes the post-quantum path is therefore triage, and the costliest substitutes should go only to data that needs them.

Migration itself takes years, so it must also be ordered.
A database cannot switch primitives the way a TLS library can.
It must re-encrypt large, live data together with its indexes, replicas, and backups, rotate the key hierarchies that wrap its data keys, redesign operators that have no post-quantum counterpart, re-tune its physical design around substitutes with a different cost shape, and coordinate with every other party to its multi-party protocols.
Past transitions have been slow, and NIST will retire SHA-1 entirely only in 2030, long after it was shown to be weak~\cite{nist2022sha1}.
If migration takes $y$ years and data must stay secret for $x$ years, protection is already late whenever $x+y$ exceeds the time to Q-day~\cite{mosca2018cybersecurity}, so a system must decide what to migrate first as well as what to migrate.

HNDL makes this triage hard to get right.
At Q-day everything harvested under classical protection becomes plaintext, and from it an adversary can infer data that post-quantum schemes protect.
Suppose two hospitals compute the average cholesterol of patients who are diabetic at one and had a bypass at the other.
Hospital~A's ward schedule matters for days, but a stay in its diabetes clinic reveals a diagnosis that A must protect for decades, so the schema's own dependencies and denial constraints become inference channels.

The join transcript that the other hospital keeps reveals the identifiers it was computed from, and a query that returns classically protected and post-quantum-protected rows together lets an adversary read the predicate off the classical ones at Q-day.
Versions, which databases keep for time-travel queries, in lakehouse snapshots, and in backups, add channels of their own.
If A migrates its patient table to post-quantum encryption, last quarter's snapshot still reveals every diagnosis, which does not go away, and a later discharge to hospice reveals a terminal prognosis written months earlier.
Inference control in multilevel secure databases~\cite{brodsky2000secure} faced similar channels with fixed security levels.
Here the labels are times, the adversary is retrospective, and a mistake cannot be undone, because re-encryption does not reach a copy that was already harvested.

\vision{\textbf{Database systems must begin the post-quantum transition now, with a clear division of labor between data owners and the system.}
Owners declare how long their data must stay secret and what leakage they tolerate.
The system finds where data rests on factoring or discrete logarithms, in operators, transcripts, key hierarchies, logs, and backups as well as on the wire, determines what must be protected by carrying each horizon to everything derived from the data and to every version, and chooses and migrates the protection of each item at least cost as parameters and estimates of Q-day change.}

\noindent Waiting only adds to the loss, since everything harvested under classical protection before the migration stays exposed.
Owners cannot do the system's part by hand, because it depends on lineage, query plans, physical artifacts, and retention that only the system sees, and it is a physical design and query planning problem of the kind that cost-based optimizers and physical design advisors already solve.
We formulate it as \emph{horizon-partitioned secure data management}, in which each item carries a sensitivity label derived from its \emph{confidentiality horizon}, the time it must stay secret.
The system must be \emph{horizon-secure}, so that nothing readable at Q-day reveals data whose horizon outlasts it, and \emph{cross-version secure}, so that this holds for every version it retains or ever retained.
The goal is \emph{cryptographic independence}, by analogy with data independence, in which applications state how long data must stay secret and the system chooses and changes the cryptography beneath them.

\noindent\textbf{Contributions.}
(1)~\emph{Vision} (\S\ref{sec:horizon}). Horizon-partitioned secure data management, covering what owners declare (horizon sensitivity), what the system must protect (horizon security, which extends partitioned data security~\cite{mehrotra2020panda} to an adversary that harvests before Q-day and computes after it, and cross-version security over every retained version), and how the system protects and migrates data (partitioning as physical design, migration order, and the architecture of a horizon-partitioned DBMS).
(2)~\emph{Quantum exposure in secure data management} (\S\ref{sec:primer}). A running example that locates every quantum-vulnerable copy a query plan leaves, an HNDL attack on a deployed protocol, and a threat model.
(3)~\emph{The post-quantum cost} (\S\ref{sec:tax}). A microbenchmark of time, storage, and transfer at the primitive, operator, query, and use-case levels, which shows where migration is a parameter change and where it forces redesign.
(4)~\emph{Open questions for migration} (\S\ref{sec:agenda}). Problems the community must solve to migrate, from auditing exposure and deciding what to protect to redesigning operators that have no post-quantum counterpart and executing the migration, with anchor problems.

\section{Background: Quantum Risk in Secure Data Management}
\label{sec:primer}

\subsection{Running Example: Harvest Now, Decrypt Later}
\label{sec:example}\label{sec:attack}

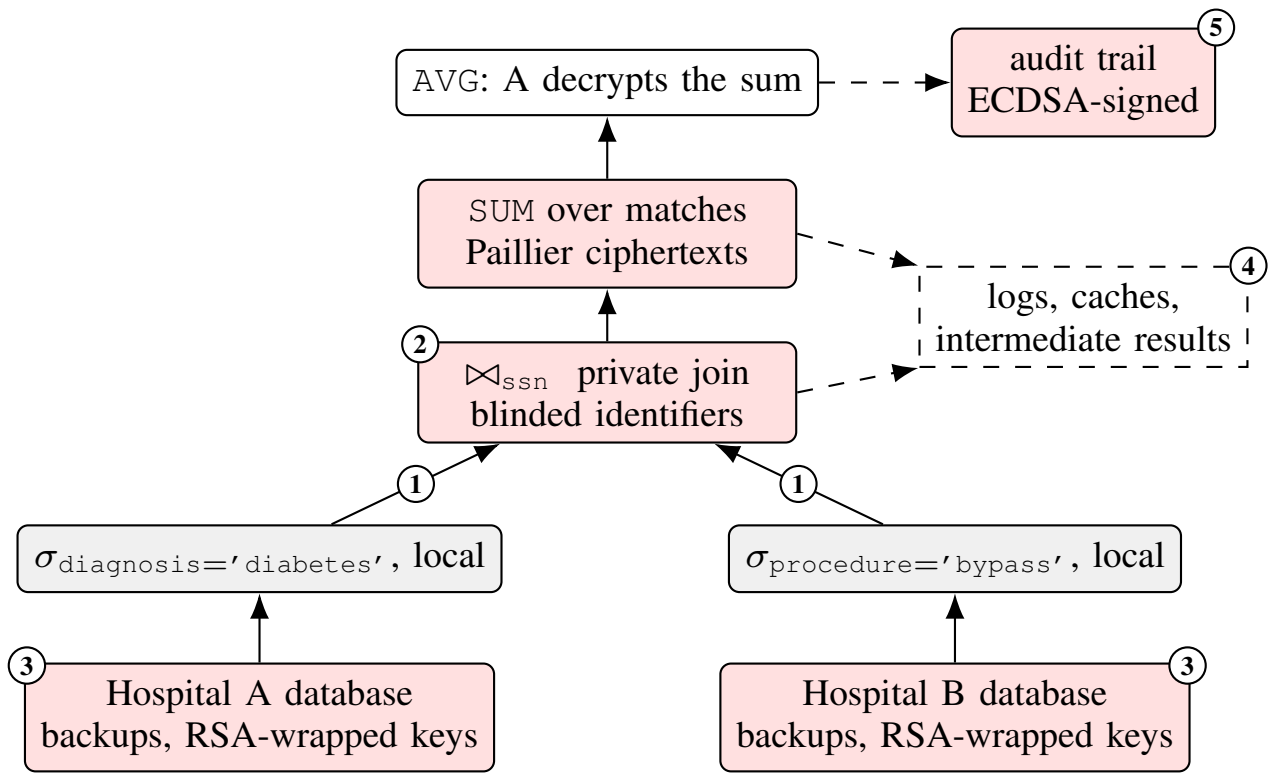
\begin{figure}[t]
\centering
\begin{tikzpicture}[font=\scriptsize, >=Latex,
  op/.style={draw, rounded corners=2pt, align=center, inner sep=3pt, minimum width=25mm},
  vul/.style={op, fill=red!12},
  loc/.style={op, fill=gray!12},
  tag/.style={circle, draw, fill=white, inner sep=0.9pt, font=\tiny\bfseries}]
\node[vul] (da) at (0,0) {Hospital A database\\backups, RSA-wrapped keys};
\node[vul] (db) at (4.6,0) {Hospital B database\\backups, RSA-wrapped keys};
\node[loc] (fa) at (0,1.05) {$\sigma_{\texttt{diagnosis}=\texttt{'diabetes'}}$, local};
\node[loc] (fb) at (4.6,1.05) {$\sigma_{\texttt{procedure}=\texttt{'bypass'}}$, local};
\node[vul] (join) at (2.3,2.15) {$\bowtie_{\texttt{ssn}}$\ \ private join\\blinded identifiers};
\node[vul] (agg) at (2.3,3.2) {\texttt{SUM} over matches\\Paillier ciphertexts};
\node[op] (out) at (2.3,4.2) {\texttt{AVG}: A decrypts the sum};
\node[draw, dashed, align=center, inner sep=3pt] (log) at (5.45,2.65) {logs, caches,\\intermediate results};
\node[vul, minimum width=0pt] (aud) at (5.45,4.2) {audit trail\\ECDSA-signed};
\draw[->] (da) -- (fa);
\draw[->] (db) -- (fb);
\draw[->] (fa) -- node[tag, pos=0.5] {1} (join);
\draw[->] (fb) -- node[tag, pos=0.5] {1} (join);
\draw[->] (join) -- (agg);
\draw[->] (agg) -- (out);
\draw[->, dashed] (join.east) -- (log.south west);
\draw[->, dashed] (agg.east) -- (log.north west);
\draw[->, dashed] (out.east) -- (aud.west);
\node[tag] at ($(join.north west)+(0.02,-0.02)$) {2};
\node[tag] at ($(da.north west)+(0.02,-0.02)$) {3};
\node[tag] at ($(db.north east)+(-0.02,-0.02)$) {3};
\node[tag] at (log.north east) {4};
\node[tag] at (aud.north east) {5};
\end{tikzpicture}
\caption{The running example's plan. Shaded steps rest on discrete logarithms or factoring, and markers (1)--(5) are the exposures in the text.}
\label{fig:plan}
\end{figure}

Two hospitals want the average cholesterol of patients with diabetes at Hospital~A and a bypass at Hospital~B.
{\small
\begin{verbatim}
  SELECT AVG(A.cholesterol_level)
  FROM hospital_A.patients A
  JOIN hospital_B.patients B ON A.ssn = B.ssn
  WHERE A.diagnosis = 'diabetes'
    AND B.procedure = 'bypass';
\end{verbatim}
}
Neither hospital may show the other its patients.
A secure planner therefore runs each filter locally and computes the join and the average with a \emph{private join-and-aggregate} protocol (Figure~\ref{fig:plan}), which Google deployed and open-sourced~\cite{ion2020deploying,googlepjc_repo} and which the platform underlying \scql also uses~\cite{fang2024scql,secretflow_psi}.
The protocol hides identifiers by \emph{blinding}, which scrambles them with each hospital's secret key so that matching patients still match, and hides values with Paillier's \emph{additively homomorphic encryption}, which lets B add encrypted values that only A can decrypt.
B learns only how many patients match, and A only the sum.

Every shaded element of the plan is secure today because it rests on factoring or discrete logarithms, which no classical computer solves at deployed key sizes.
Shor's algorithm solves both on a large quantum computer~\cite{shor1994algorithms}, so both fall on Q-day, when such a machine first exists.
The adversary does not need to act on Q-day.
It needs only copies made before it, and the plan leaves such copies throughout.

\smallskip
\noindent\emph{(1)~On the wire.}
Traffic between the hospitals is encrypted under session keys agreed with Diffie--Hellman or RSA.
Anyone who records it, at either hospital's network edge or in between, reads every message after Q-day.

\smallskip
\noindent\emph{(2)~In the protocol.}
B needs no eavesdropping, because it is the intended recipient of A's blinded identifiers and encrypted values.
After Q-day it recovers A's blinding key from these messages, tries all $10^9$ possible Social Security numbers in about 25 core-hours, and factors A's encryption key.
It then holds the Social Security number and cholesterol level of every diabetic patient of Hospital~A, although the protocol was designed to tell it one number.
Our run of this attack on P-256 as deployed~\cite{googlepjc_repo}, with the two quantum steps simulated, recovered all 300 of A's records from a session in which only 100 patients matched.
Running the join as generic MPC does not escape, since its oblivious transfers are bootstrapped with Diffie--Hellman and a counterparty that breaks them can recover the other side's inputs.
A trusted execution environment fails too, because its keys arrive over a channel agreed with elliptic-curve Diffie--Hellman and a recorded provisioning session yields them.

\smallskip
\noindent\emph{(3)~At rest.}
Each hospital encrypts its database under data keys wrapped with RSA, as in a mainstream column-encryption feature~\cite{antonopoulos2020always}, and its backups, replicas, and snapshots carry the wrapped keys beside them.
The RSA public key is rarely kept secret, so one factorization opens every record of every patient in a stolen backup, far beyond this query.

\smallskip
\noindent\emph{(4)~In logs and intermediate results.}
Drivers, proxies, and the protocol library keep logs, caches, and intermediate results, and each run of the query adds another transcript under the protection of~(2).

\smallskip
\noindent\emph{Deletion} reaches none of these copies.
If a patient asks Hospital~A to erase her record, A can delete the record or destroy the key that encrypts it, but the key survives, wrapped under RSA, in A's older backups, and the record sits in B's transcripts and in logs.
After Q-day both can be read again.

\smallskip
\noindent\emph{(5)~In the audit trail.}
Hospitals keep audit trails of who accessed which patient records.
If the entries are signed with ECDSA, then from Q-day on anyone can forge entries that verify, including entries dated years earlier, and the trail no longer shows who accessed what.

\smallskip
\noindent This is \emph{harvest now, decrypt later} at work in a database.
The query was secure when it ran, and the adversary only kept copies that the plan produced in the normal course of its work.
After Q-day those copies reveal far more than the protocol was designed to release, at a time when the medical records are still sensitive.
Nothing the hospitals do on that day reaches the copies already harvested, and the same day makes their signed audit trail forgeable.

\subsection{Cryptographic Techniques Under a Quantum Adversary}
\label{sec:breaks}\label{sec:conditional}

\begin{table}[t]
\caption{Effect of a Quantum Adversary on Each Family}
\label{tab:primer}
\centering
\footnotesize
\setlength{\tabcolsep}{3pt}
\begin{tabularx}{\columnwidth}{@{}lccc>{\raggedright\arraybackslash}X@{}}
\toprule
\textbf{Family} & \textbf{Q1} & \textbf{Q2} & \textbf{Q3} & \textbf{Survives when} \\
\midrule
Symmetric & \emptyc & \fullc & \emptyc & keys are 256-bit \\
Factoring, discrete log & \fullc & \emptyc & \emptyc & never \\
Lattice & \emptyc & \fullc & \fullc & parameters track cryptanalysis \\
Information-theoretic & \emptyc & \emptyc & \emptyc & servers do not collude, and channels and preprocessing are post-quantum \\
Trusted hardware & \halfc & \emptyc & \emptyc & attestation and provisioning are post-quantum \\
\bottomrule
\end{tabularx}

\vspace{2pt}
{\footnotesize\raggedright \fullc~affected, \halfc~partly affected, \emptyc~unaffected.\par}
\end{table}

A quantum adversary affects each cryptographic technique of secure data management according to the assumption it rests on (Table~\ref{tab:primer}).
Shor's algorithm solves factoring and discrete logarithms in polynomial time and \emph{breaks} every scheme built on them (Q1)~\cite{shor1994algorithms}.
Grover's algorithm speeds up brute-force search only quadratically~\cite{grover1996fast}, which \emph{erodes} security margins that larger keys restore (Q2).
A scheme is \emph{post-quantum} if its assumption is believed to resist quantum computers, a belief that may still \emph{fail} (Q3).
\begin{itemize}[leftmargin=1em, itemsep=2pt, topsep=3pt]
\item \textbf{Symmetric primitives} (AES, hash functions, MACs) underlie deterministic, order-revealing, and searchable encryption, ORAM, and encryption at rest.
Quantum search at best halves their bit security, so 256-bit keys suffice~\cite{grover1996fast,bennett1997strengths}.

\item \textbf{Factoring and discrete-logarithm schemes} (RSA, Paillier~\cite{paillier1999public}, Diffie--Hellman, elliptic curves, pairings) wrap keys, aggregate encrypted values, blind identifiers for private set intersection, and sign attestations and ledger entries.
Shor's algorithm breaks all of them at any key size, including both tools of the running example.

\item \textbf{Lattice schemes} (ML-KEM, ML-DSA, and the FHE schemes BGV/BFV~\cite{brakerski2014leveled,fan2012somewhat}, CKKS~\cite{cheon2017ckks}, and TFHE~\cite{chillotti2020tfhe}) are post-quantum, with parameters set against the best known attacks~\cite{albrecht2015concrete,bossuat2024security}.
FHE stays post-quantum only if its released results do not expose the secret key~\cite{li2021security,cheon2024attacks} and its keys are distributed post-quantum, and unlike key exchange it cannot be paired with a classical scheme.

\item \textbf{Information-theoretic techniques} (secret sharing~\cite{shamir1979share}, one-time pads, differential privacy noise~\cite{dwork2006calibrating}) rest on no hardness assumption.
A secret-shared database~\cite{gupta2019obscure,li2021prism,bogdanov2008sharemind} is secure while fewer servers than the threshold collude and its shares and preprocessing arrive post-quantum.

\item \textbf{Trusted hardware} (SGX, TDX, SEV-SNP) is unaffected, but its ECDSA attestation and ECDHE key provisioning~\cite{intel_dcap,amd_snp_abi,knauth2018integrating} must move to post-quantum schemes.
\end{itemize}

\subsection{Threat Model}
\label{sec:threat}

The data owner and its client or proxy are trusted and hold the keys.
The adversary obtains data from one or more views, which may belong to one entity, as when a cloud provider runs the server and keeps its backups.
The \emph{network} \advN records traffic among clients, servers, and parties.
The \emph{server} \advS, an honest-but-curious host, holds ciphertexts, indexes, wrapped keys, and evaluation keys, and observes queries and access patterns.
A \emph{protocol counterparty} \advP follows a federated protocol and keeps its view of every session, as Hospital~B does in the running example.
A \emph{backup holder} \advB obtains state at rest together with the wrapped key hierarchy stored beside it~\cite{antonopoulos2020always}.
Post-quantum TLS removes \advN without touching the DBMS, which leaves \advS, \advP, and \advB for data management.

The adversary acts in two phases separated by Q-day $\tq$, whose unknown date we treat as a parameter.
Before $\tq$ it is classical and passive.
It follows every protocol and records its growing view $V$.
After $\tq$ it is quantum.
It computes offline on $V$ and can forge classical signatures.

Against confidentiality, the adversary wins if it learns more than the system admits to classical adversaries about data that must still be secret at $\tq$.
Everything in $V$ that rests on a Q1 assumption opens at once, so this loss is retroactive.
Against authenticity, it wins if it forges evidence that a verifier accepts after $\tq$.
A signature checked before $\tq$ stays checked, and evidence re-signed with a post-quantum scheme in time carries over~\cite{bindel2017transitioning}, so this loss starts at $\tq$, which is why NIST puts encryption and key establishment first~\cite{nist2026ir8547}.

We assume that symmetric primitives with 256-bit keys and the post-quantum assumptions hold, leaving Q2 to parameters and Q3 to planning.
Active attacks before $\tq$, side channels, and plaintext copies in logs and caches are classical problems and out of scope.

\section{Microbenchmark: Measuring the Post-Quantum Cost}
\label{sec:tax}

This section measures the post-quantum cost in time, storage, and transfer and closes with observations (\S\ref{sec:observations}).

\subsection{Method}
\label{sec:method}

We benchmark the cost of post-quantum protection at the primitive, operator, query, and use-case levels.
At the \emph{primitive} level we compare key establishment, key wrapping, signatures, symmetric encryption, and additively homomorphic encryption, each classical primitive at the parameters in common use today (X25519 and P-256, RSA-2048, ECDSA P-256, Paillier-2048, AES-128) against its post-quantum replacement at its common parameters (ML-KEM-768, ML-DSA-44 and -65, AES-256, BFV), and we show separately what raising the classical parameters would cost.
At the \emph{operator} level we implement selection, join, and aggregation with these primitives, taking CryptDB~\cite{popa2011cryptdb} as a case study, and replace each classical primitive with its post-quantum counterpart.
At the \emph{query} level we run TPC-H queries end to end over databases built from these operators.
At the \emph{use-case} level we take use cases in which no single party may hold every key, namely many writers that encrypt for one aggregator, tuples that third parties verify, and key hierarchies that wrap data keys under a public master key.
Both sides of every comparison compute the same function and reveal the same thing against a classical adversary, so they differ only in what a quantum adversary learns later.
BFV appears twice, with one value per ciphertext and with 8{,}192 values packed into one, because packing pays off only when values are encrypted and aggregated together.
We measure client and server time, stored bytes, and bytes moved, per operation, amortized over a table, and per update.
Where bytes dominate, we express them as transfer time over a link and as pages a query touches.
The code and results are publicly available.\footnote{\url{https://github.com/zshufan/PQSecDatabaseBench}}

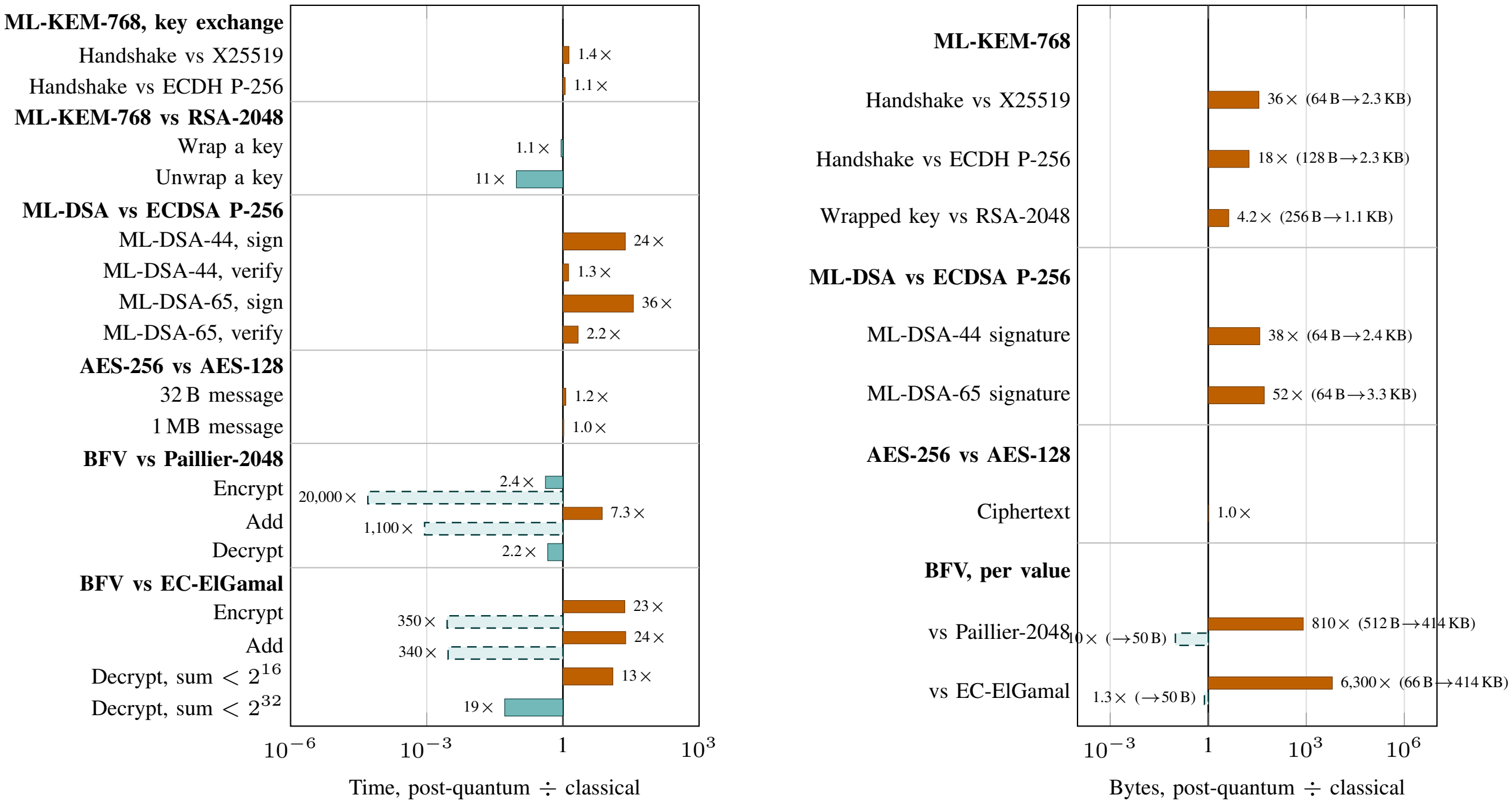
\begin{figure*}[t]
\centering
\input{figures/fig_primitives.tex}
\caption{Primitive costs, common classical parameters against common post-quantum ones, as post-quantum over classical on one core. Orange bars mark a higher post-quantum cost and teal bars a lower one, by the factor shown. Filled bars show BFV with one value per ciphertext and dashed boxes with 8{,}192 values packed into one.}
\label{fig:prim}
\end{figure*}

\begin{figure}[t]
\centering
\input{figures/fig_scaling.tex}
\caption{Raising classical security parameters. Time per operation relative to the parameter in common use, with post-quantum parameter sets (dashed) at their NIST level. Points are, by level, RSA 2048/3072/7680, ECDSA P-256/384/521, ML-KEM-768/1024, and ML-DSA-44/65/87.}
\label{fig:scaling}
\end{figure}
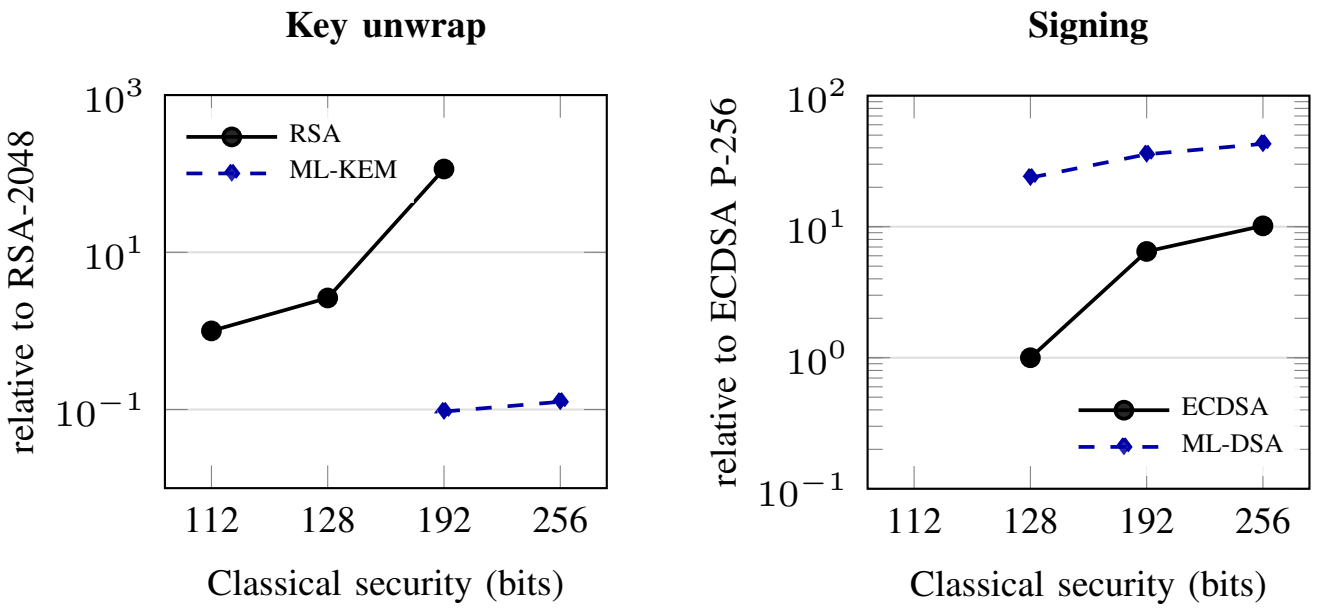

\subsection{Primitive Level}

In Figure~\ref{fig:prim}, post-quantum key establishment costs about as much as what it replaces, and signing costs more.
An ML-KEM-768 handshake, key generation included, takes $1.4\times$ the time of X25519 and $1.1\times$ that of ECDH P-256, and ML-KEM unwraps a key $11\times$ faster than RSA-2048, while ML-DSA in OpenSSL~4.0 signs 24--36$\times$ and verifies 1.3--2.2$\times$ slower than ECDSA P-256.
Bytes grow 18--36$\times$ per handshake (to 2.3\,KB), $4\times$ per wrapped key (to 1.1\,KB), and 38--52$\times$ per signature (to 2.4--3.3\,KB), while AES-256 nearly matches AES-128 in speed.

For additively homomorphic encryption the comparison hinges on packing.
Our BFV parameters ($N=8192$, 202-bit modulus) are 128-bit secure under the HE standard's classical and quantum estimates~\cite{albrecht2018standard}.
With one value per ciphertext, BFV adds 7--24$\times$ slower than Paillier-2048 and EC-ElGamal~\cite{elgamal1985public} and stores 810--6{,}300$\times$ more, 414\,KB per value.
Packing 8{,}192 values per ciphertext makes it orders of magnitude faster per value, but the 414\,KB ciphertext becomes the unit of storage, update, and release.
ASHE~\cite{papadimitriou2016seabed} uses only AES and is faster still, but it tells the decryptor which rows were summed, so it fits only when the data owner decrypts.

Matching classical security instead would only flatter the post-quantum side (Figure~\ref{fig:scaling}).
At 192-bit classical security an RSA unwrap costs $115\times$ as much as at 2048 bits, and ECDSA signing costs 6--10$\times$ as much above 128 bits, while ML-KEM unwrapping and ML-DSA signing grow by at most $1.8\times$, even at the level-5 sets the NSA requires~\cite{nsa_cnsa2}.
A migration replaces the parameters in use, so we compare against those.

\subsection{Operator Level}

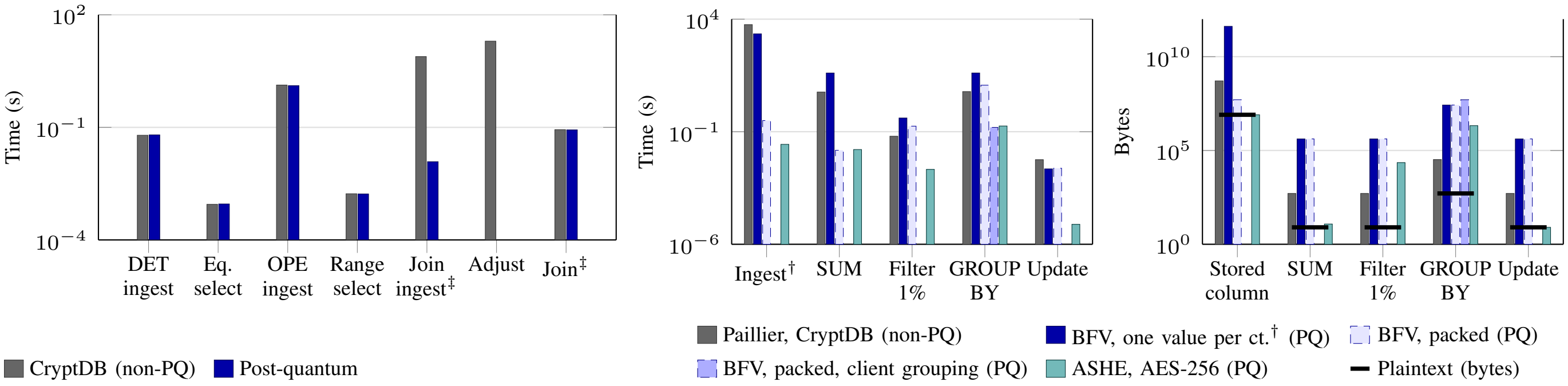
\begin{figure*}[t]
\centering
\input{figures/fig_micro.tex}
\caption{CryptDB's operators on a million rows, classical (gray) and post-quantum (blue, teal). Dashed boxes are BFV with 8{,}192 values per ciphertext, and black ticks mark plaintext bytes. $^\ddagger$Post-quantum join columns share a deterministic key from ingest. $^\dagger$Projected from measured unit costs.}
\label{fig:micro}
\end{figure*}

CryptDB encrypts each column in layers, called onions, and the server computes on the layer an operator needs~\cite{popa2011cryptdb}.
We take it as the case study because it is the best-known classical design, carried into industry by SAP on HANA~\cite{cryptdb_web}, and its operators use symmetric primitives for equality, range, and join and public-key ones for aggregation and for re-keying join columns.
Its proxy holds every key.
We run it with Paillier-2048 and P-256 in place of its published Paillier-1024 and P-192, and build its post-quantum version with AES-256 for the symmetric layers and BFV or ASHE for aggregation.
Its adjustable join has no post-quantum counterpart, so the post-quantum join columns share a deterministic key from ingest, which reveals their equalities before any join runs and is the only difference in leakage.

Figure~\ref{fig:micro} shows that the symmetric layers cost the same on both sides and that aggregation makes the difference.
Paillier is the slowest, at a projected 1.6\,h to encrypt a million values and 6\,s for each \texttt{SUM}, and packed BFV and ASHE are 360 to 210{,}000 times faster.
Packed BFV loses to Paillier on selective filters and on \texttt{GROUP BY} over unordered rows, where it must mask every ciphertext holding a selected row, and it rewrites 414\,KB to update one row.
Without packing, BFV aggregates 6.5--7$\times$ slower than Paillier.
An 8\,MB column grows to 512\,MB with Paillier, 51\,MB with packed BFV, and 414\,GB with unpacked BFV, while ASHE keeps it at 8\,MB and is the fastest throughout.
ASHE's results carry the ids of the summed rows, which, like BFV's per-slot partial sums, tell the key-holding proxy nothing new.

\subsection{Query Level}

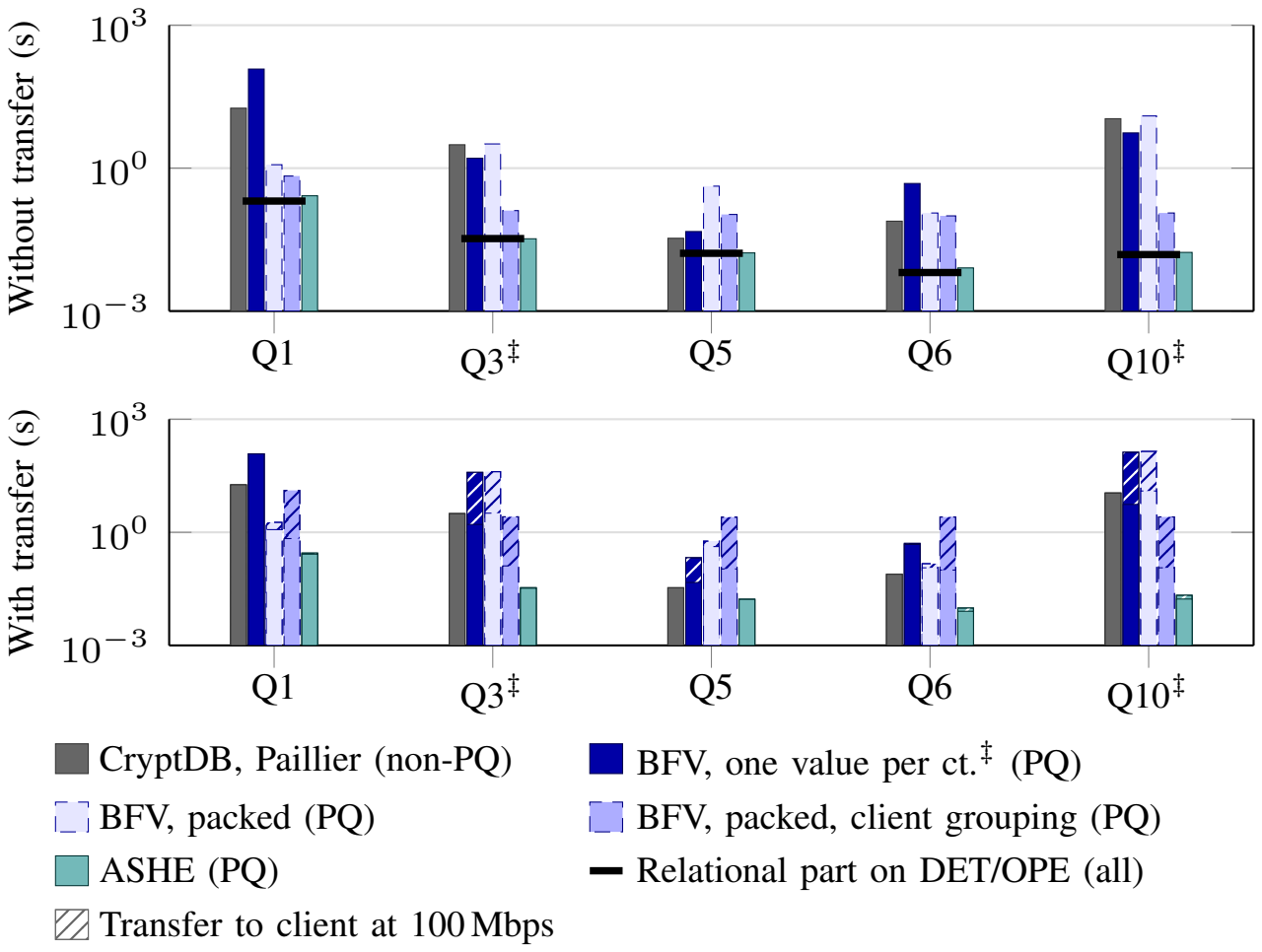
\begin{figure}[t]
\centering
\input{figures/fig_tpch.tex}
\caption{TPC-H queries at scale factor 0.1, without (top) and with (bottom) the transfer of results to the client at 100\,Mbps, whose share is hatched. Dashed boxes are packed BFV, and black ticks mark the relational part. $^\ddagger$Projected from measured per-ciphertext costs.}
\label{fig:tpch}
\end{figure}

Figure~\ref{fig:tpch} runs TPC-H Q1, Q3, Q5, Q6, and Q10 over these operators, with MONOMI's precomputation of aggregated expressions~\cite{tu2013processing}.
Relational work costs the same on both sides, so aggregation again decides.
With ASHE, the post-quantum database answers every query faster than CryptDB, in 8\,ms to 0.26\,s against up to 18\,s.
Packed BFV wins on Q1, Q3, and Q10, the latter two with client-side grouping, and loses on Q5 and Q6, which aggregate few rows.
Bytes can erase these gains, since each BFV group result is a 414\,KB ciphertext.
With transfer at 100\,Mbps and round trips ignored, server-side BFV takes 41\,s on Q3 and 140\,s on Q10 against 3.1\,s and 11\,s for CryptDB, client-side grouping beats CryptDB only above 21--81\,Mbps, and ASHE beats it above 2.5\,Mbps.
Packing columns into one Paillier plaintext, as in MONOMI, would cut Q1 by at most $5\times$ and change no ordering.

\subsection{Public-Key Use Cases}
\label{sec:pksettings}

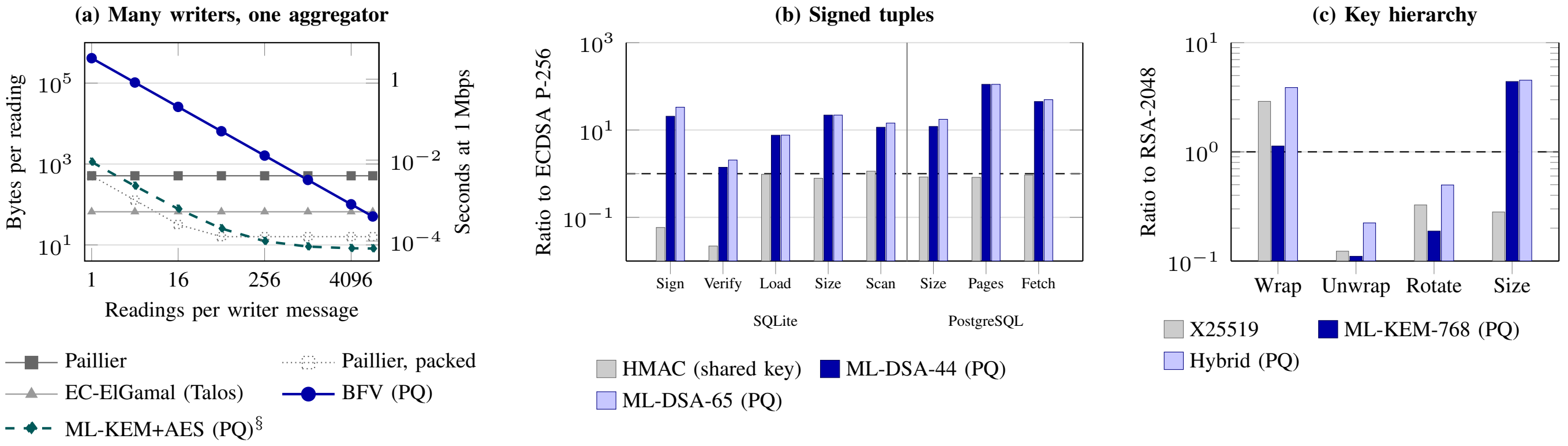
\begin{figure*}[t]
\centering
\input{figures/fig_pk.tex}
\caption{Use cases that require public-key structure. (a) Bytes per reading for writers that hold only a public key, with upload time at 1\,Mbps (right axis). (b) A signed table of 50{,}000 rows, relative to ECDSA P-256. Pages counts the buffers touched to fetch every signature. (c) Wrapping, unwrapping, and rotating 100{,}000 data keys, relative to RSA-2048-OAEP. $^\S$Cannot be aggregated.}
\label{fig:pk}
\end{figure*}

Where no single party may hold every key, public-key operations cannot be avoided.
Figure~\ref{fig:pk} compares classical and post-quantum costs in such use cases.

\smallskip
\noindent\emph{Many writers, one aggregator.}
Devices encrypt readings that a server aggregates for an owner, as in Talos~\cite{shafagh2015talos}, so each device holds only a public key.
A device that sends one reading at a time pays 66 bytes with EC-ElGamal and 414\,KB with BFV, which catches up only at about 6{,}300 readings per message.
Over a 1\,Mbps uplink, as on low-power cellular IoT links, that is 3.3\,s of transmission per reading against 0.5\,ms.
ML-KEM with AES is compact but cannot be aggregated.

\smallskip
\noindent\emph{Tuples that third parties verify.}
Ledger databases, verifiable databases, and blockchains sign each tuple so that anyone can check it.
With ML-DSA-44 instead of ECDSA P-256, each 100-byte tuple carries a 2{,}420-byte signature, 24 times its payload, and a signed table grows 12--22$\times$ and loads 8--15$\times$ slower in SQLite and PostgreSQL.
The signature leaves one row per SQLite page, so a scan of any column reads 50{,}123 pages instead of 2{,}281.
PostgreSQL moves it out of line~\cite{postgres_toast}, so a scan of the payload is unaffected, but fetching every signature touches 151{,}047 buffers instead of 1{,}360 and takes $45\times$ longer.
The 136\,MB of signatures exceed the default 128\,MB buffer pool, so a repeated fetch still reads 16{,}449 pages from outside it, and a 1\,GB pool holds 4.1 million ECDSA-signed tuples but 0.34 million with ML-DSA-44.
A 3{,}309-byte ML-DSA-65 signature exceeds PostgreSQL's B-tree key limit and cannot be indexed.

\smallskip
\noindent\emph{Key hierarchies.}
Encrypted databases keep data keys, one per column, partition, tenant, or user, wrapped under an asymmetric master key, as Always Encrypted does with its column master keys~\cite{antonopoulos2020always}.
Writers and backup jobs wrap keys with the public key, and only the holder of the private key, often a hardware module, unwraps them.
We wrap, unwrap, and rotate 100{,}000 data keys of 256 bits under RSA-2048-OAEP, X25519 in the manner of HPKE~\cite{rfc9180}, ML-KEM-768, and a hybrid of the last two.
Counting the symmetric key wrap, ML-KEM unwraps $9\times$ faster than RSA, rotates the master key $5\times$ faster (8\,s against 43\,s), wraps at about the same speed, and is faster than X25519 in all three.
The price is in bytes.
A wrapped key grows from 256 bytes with RSA, or 72 with X25519, to 1{,}128, which matters only when keys are as fine-grained as rows.
Even the hybrid rotates twice as fast as RSA.

\subsection{Observations from the Microbenchmark}
\label{sec:observations}

\keypoint{O1: Systems built on symmetric cryptography change little.}{Their primitives need only 256-bit keys, and their exposure lies in how keys reach them.}
Their own operators cost the same after migration, and so do those of other systems whose operators are symmetric, such as the deterministic and randomized encryption of Always Encrypted~\cite{antonopoulos2020always}, searchable symmetric encryption~\cite{curtmola2006searchable}, ORAM~\cite{stefanov2013path}, and ASHE~\cite{papadimitriou2016seabed}.
What such a system must migrate is the public-key machinery around it, the handshake that carries its queries and the master key that wraps its data keys.
A harvested backup that holds data keys wrapped under RSA opens after Q-day together with everything they encrypt.
Both replacements take about as much time as before and pay mainly in bytes, 2.3\,KB per handshake against 64.

\keypoint{O2: Where one party holds every key, post-quantum protection can compute faster but moves more bytes.}{A symmetric construction or a packed lattice operation then replaces classical public-key encryption and matches or beats it in time.}
The speedups at the operator and query levels come from retiring Paillier, which a classical CryptDB could also have replaced with ASHE because its proxy holds every key.
For BFV they depend mostly on packing, which makes a 414\,KB ciphertext the unit of every result, so the transfer to the client can reverse the outcome on slower links.

\keypoint{O3: Post-quantum protection is far more expensive where public-key operations are per data item.}{That is the case when no single party may hold every key and each reading or tuple carries its own ciphertext or signature.}
Writers that may not decrypt each other's data must encrypt every reading under a public key, and third parties that verify tuples need a signature on every tuple.
A key hierarchy applies one public-key operation per data key instead and pays little.
What separates them is how often the cost is paid.
Lattice ciphertexts amortize only over thousands of values, and post-quantum signatures and key material are kilobytes, which turn into time wherever bandwidth or pages are the bottleneck.
When the decryptor may not learn which rows were combined, ASHE and client-side grouping are ruled out as well, leaving server-side BFV, which ships up to 1.6\,GB of results for one TPC-H query.
Parties that do not share keys must also redesign the join (O4) and fold BFV results before release (O5).

\keypoint{O4: Some operators have no post-quantum counterpart.}{They rely on algebraic structure that lattice and symmetric primitives lack, and must be redesigned.}
The join of the running example needs blinding that commutes, $(H(u)^{k_B})^{k_A}=(H(u)^{k_A})^{k_B}$, and ML-KEM provides no such operation.
Isogeny group actions such as CSIDH~\cite{castryck2018csidh} do commute, but they are far slower, unstandardized, and of debated quantum security.
Liu et al.~\cite{liu2026pqpsi} show that the leading small-set PSI protocol~\cite{rosulek2021compact} depends on properties of Diffie--Hellman that no post-quantum KEM candidate satisfies, and their post-quantum replacement costs $1.25$--$5.92\times$ the latency and $16.7\times$ the communication.
\cryptdb's adjustable join re-keys a column at the server with an elliptic-curve key-homomorphic function~\cite{popa2011cryptdb}, and the known lattice-based key-homomorphic PRFs are only approximately homomorphic and far larger~\cite{boneh2013key}, which is why our post-quantum join columns share a key from ingest.
At the protocol layer, a KEM cannot stand in for Diffie--Hellman wherever a protocol uses static keys on both sides or non-interactive agreement~\cite{cfrg_mlkem,brendel2020towards}, and IETF guidance warns that the transition may require redesigning protocols~\cite{ietf_pqc_engineers}.
Pairing-based tools used for commitments and proofs in verifiable databases have post-quantum counterparts only at much larger sizes.
The same holds for aggregate signatures~\cite{boneh2003aggregate}.
Outsourced databases condense the signatures on a query result into one~\cite{mykletun2006authentication}, and blockchains, which are decentralized databases, combine the BLS signatures of hundreds of thousands of validators into one~\cite{ethereum_pq}, while none of the standardized post-quantum signatures aggregates.
By contrast, PSI built on OT extension~\cite{pinkas2018scalable,kolesnikov2016efficient} is symmetric apart from a constant number of base OTs, which have lattice-based instantiations~\cite{peikert2008framework}, so for it migration is nearly free.
The protocol a system happened to choose decides between a parameter change and a redesign.

\keypoint{O5: The substitutes that exist are not drop-in.}{They change an operator's cost shape, what it may release, and physical design.}
\emph{Cost shape.}
Packing makes a vector of 8{,}192 rows the unit of storage and update.
The plaintext modulus must then be chosen for the largest sum (with modulus $65{,}537$, a sum of cholesterol readings wraps after about 200 rows), which constrains every other parameter.
A grouped sum, which costs Paillier one multiplication per row whatever the number of groups~\cite{popa2011cryptdb,tu2013processing}, needs packed rows of a group to be clustered, masked once per group per ciphertext, or shipped to the client, so the same plan improves under one workload and regresses under another.
ASHE needs a fresh id for every update.
\emph{Release.}
Paillier decryption is exact, so returning the results of honest computations is covered by IND-CPA~\cite{li2021security}.
Lattice schemes decrypt with noise and with a failure probability that libraries set for performance, and released results can leak the secret key.
A database releases results by design, so a substitution that keeps the release path unchanged opens an attack surface, and closing it (smaller failure probability, noise flooding, limits on who sees which decryptions) costs performance.
Packing adds a second problem.
A packed \texttt{SUM} ends as per-slot partial sums, which reveal more than the total unless they are folded with rotations, which need key switching, or masked.
\emph{Physical design.}
Kilobyte signatures change how many rows fit on a page, move out of line, and can exceed index key limits, so layouts, plans, and indexes sized for 64-byte signatures no longer fit.
\emph{Products and standards.}
Database key hierarchies still wrap classically, as Always Encrypted accepts only RSA-OAEP for its column master keys~\cite{ms_cek,antonopoulos2020always}, although cloud key managers now offer ML-KEM~\cite{aws_kms_mlkem,gcp_kms_mlkem}.
Hybrid schemes, which French and German agencies recommend while lattice assumptions mature~\cite{anssi2023pqc,bsi_tr02102}, pay for both.

\smallskip
Systems can therefore migrate now where a symmetric or packed lattice construction fits, and will run mixed deployments elsewhere for a long time, which is the subject of \S\ref{sec:horizon}.

\section{Vision: Horizon-Partitioned Secure Data Management}
\label{sec:horizon}

In a horizon-partitioned DBMS, data owners state what they know, which is how sensitive each kind of data is and how long it must stay secret, and the system does the rest.
Nobody knows when Q-day will come, so the system treats its date as a planning parameter and revises its decisions as estimates move.
Consider the running example.
Hospital~A declares that diagnoses and cholesterol readings must stay secret for the patients' lifetimes, that its ward schedule \texttt{encounters} (\texttt{ssn}, \texttt{ward}, admission and discharge times, \texttt{disposition}) matters for days, and that the average the query computes may be released.
From this the system works out that the identifiers in B's copy of the join transcript, the old snapshots and backups of \texttt{patients}, and the ward entries that place a patient in the diabetes clinic all need post-quantum protection, while bed assignments in other wards and the released average do not.
It then chooses the cheapest protection that achieves this, migrates to it in order, and keeps the hospitals' SQL unchanged.
The rest of this section describes what owners declare, what the system must protect, and how it protects and migrates it.

\subsection{What Owners Declare}
\label{sec:labels}

Owners declare a \emph{horizon} for each kind of data, how long it must stay secret, so each item expires at its creation time plus its horizon, which is Mosca's inequality~\cite{mosca2018cybersecurity} applied item by item.
Owners need not know when Q-day comes, since the system compares expiries with a planning date $\tq$ for Q-day that it can revise.

\begin{definition}[Horizon sensitivity]
\label{def:sensitivity}
Fix a planning date $\tq$ for Q-day.
An item is \emph{\tierL} if it expires after $\tq$, \emph{\tierS} if before, and \emph{\tierP} if it needs no secrecy or its owner releases it.
\end{definition}

\noindent Sensitivity is a label on data, set by policy.
Access control already attaches time to policy, as the authority that classifies a U.S. government document must set a declassification date or event from how long the information stays sensitive~\cite{eo13526}, and temporal models restrict authorizations to time intervals~\cite{bertino1996temporal,bertino2001trbac}.
There, protection lasts until the policy releases the data, whereas here classical encryption stops protecting data at Q-day however long its label lasts.
In the running example, diagnoses and cholesterol readings are \tierL, the ward schedule is \tierS, and the released average is \tierP.
Derived objects, such as results, join matches, indexes, logs, caches, backups, and protocol transcripts, carry the labels of the data they derive from, as in information-flow control~\cite{denning1976lattice}, so the join transcript is \tierL.
Where horizons come from, since retention rules and regulations state them only in part, remains open.

\subsection{What the System Must Protect}
\label{sec:definition}
\label{sec:inference}

Labels alone do not say what must be protected, because data reveals other data, across attributes and across versions.

\subsubsection{Inference Across Attributes}
In a mixed deployment, classically protected data becomes readable at Q-day and can reveal data that post-quantum schemes protect.
It does so across attributes, as a stay in the diabetes clinic, recorded in the \tierS ward schedule, reveals a diagnosis of diabetes.
It does so through derived artifacts, as the join transcript reveals the \texttt{ssn} values it was computed from.
And it does so through queries, as a query that returns \tierS rows via a classical index and \tierL rows via a post-quantum one lets the adversary read the predicate off the \tierS rows~\cite{mehrotra2020panda}.

What data reveals often follows from the integrity constraints (which a database already declares or can discover) combined with what the adversary already knows.
A functional dependency $X \rightarrow Y$ becomes an inference channel once the adversary also knows the mapping from $X$ values to $Y$ values, whether from a public directory, from background knowledge, or from values it observed earlier.
If each specialty clinic serves one diagnosis category, then $\mathit{ward} \rightarrow \mathit{category}$, and a classically protected ward schedule reveals the category of every patient it lists.
Let $\Sigma$ be the constraints the system knows.
Data $Z$ \emph{reveals} an item $a$ if the values of $Z$, together with $\Sigma$, fix the value of $a$ and $\Sigma$ alone does not.

\begin{definition}[Horizon security]
\label{def:horizon}
A database system is \emph{horizon-secure} for Q-day $\tq$ if an adversary that harvests its data and artifacts before $\tq$, and breaks all classical cryptography after $\tq$, learns nothing more about \tierL items than what the system admits to classical adversaries, such as result sizes or access patterns, which owners accept.
\end{definition}

\noindent The adversary may read \tierS and \tierP data after Q-day, but nothing it reads may teach it about \tierL data.
The running example is not horizon-secure, since B should learn one integer and instead learns A's table, and A's ward schedule reveals diagnoses.
It suffices for horizon security that every \tierL item, and every item that reveals one under $\Sigma$, is protected by post-quantum or information-theoretic means.
Hospital~A can protect the diabetes-clinic entries like the diagnoses, record the clinic as a generic outpatient ward, or bin its queries so that co-access is uninformative.
Secure normal form~\cite{zhang2024secure} and partitioned computing~\cite{mehrotra2020panda} handle such channels for fixed sensitivity, and horizons extend them to sensitivity that expires.

\subsubsection{Inference Across Versions}
\label{sec:crossversion}
Databases rarely keep only the current version.
They keep old versions for time-travel queries \texttt{AS OF} a past time~\cite{kulkarni2012temporal}, in warehouses that retain them for days to months~\cite{dageville2016snowflake}, in lakehouse snapshots kept until they are vacuumed~\cite{armbrust2020delta}, and in backups and change logs, and an adversary may have harvested earlier versions long before Q-day.
Suppose A migrates \texttt{patients} to post-quantum encryption.
The current version is now horizon-secure, but A's data lake still holds last quarter's snapshot under RSA-wrapped keys, and copies taken before the migration are beyond A's reach.
Since a diabetes diagnosis does not go away, such a snapshot reveals the diagnosis in every later version.
In the other direction, a later hospice discharge in the ward schedule reveals a terminal prognosis written months earlier.

Rules like these extend $\Sigma$ from a single version to the sequence of versions of a record, and linear temporal logic (LTL)~\cite{pnueli1977temporal} states them precisely.
An LTL formula holds or fails at each version.
$\mathbf{G}\,\varphi$ (\emph{globally}) holds if $\varphi$ holds at this version and every later one, and $\mathbf{F}\,\varphi$ (\emph{finally}) holds if $\varphi$ holds at this version or some later one.
Hospital~A's two rules read
\begin{gather*}
\mathbf{G}\,(\texttt{diagnosis}{=}\textit{diabetes}\rightarrow\mathbf{G}\,\texttt{diagnosis}{=}\textit{diabetes}),\\
\mathbf{G}\,(\texttt{prognosis}{=}\textit{terminal}\leftrightarrow\mathbf{F}\,\texttt{disposition}{=}\textit{hospice}).
\end{gather*}
An adversary that knows a rule and reads one version learns values in others.
Under the first rule, a diagnosis of diabetes in last quarter's snapshot fixes the diagnosis in every later version, however those versions are encrypted.
Under the second, a discharge to hospice fixes the prognosis in the discharge version and in every earlier version of the record, including versions the adversary never harvested.

Across versions, $Z$ \emph{reveals} $a$ if the harvested values of $Z$, together with $\Sigma$, fix the value of $a$ in some version.

\begin{definition}[Cross-version security]
\label{def:crossversion}
Let $t_m \le t_Q$ be when a migration completes.
A database system is \emph{cross-version secure from $t_m$} for Q-day $t_Q$ if an adversary that holds every copy harvested before $t_m$, and harvests at any time in $[t_m, t_Q)$ every version then retained, learns nothing more about \tierL items after $t_Q$ than from the copies harvested before $t_m$ and what the system admits to classical adversaries.
\end{definition}

\noindent Cross-version security from $t_m$ implies that every state after $t_m$ is horizon-secure.
A migration that protects only the current version gives horizon security without cross-version security, because the snapshots, backups, and time-travel windows retained after $t_m$ still hold classically protected versions.
Hospital~A must therefore re-encrypt or drop those versions as part of the migration before they are harvested, and retention becomes a security parameter.
Copies harvested before the migration stay exposed.
Combining versions is a known attack on anonymized releases and encrypted databases~\cite{xiao2007minvariance,dwork2010continual,grubbs2017why,amjad2019breach,bost2017forward}.
What is new is that the protection of a version expires, and that old and new versions of the same record carry different protection.
Deciding what such rules reveal is PSPACE-hard for general LTL~\cite{sistla1985complexity}, and tractable classes remain open.

\subsection{How the System Protects and Migrates Data}
\label{sec:planning}
\label{sec:blueprint}

\vision{\textbf{Protect each item for as long as it must stay secret, and pay for post-quantum protection only where that requires it.}}

\noindent Where post-quantum protection costs no more than classical protection, as in systems built on symmetric cryptography or where one party holds every key, the cheapest design protects everything with it and needs no partition.
Elsewhere the system partitions the data by horizon, and choosing the partition is physical design.
The system chooses how each column or partition is represented (plaintext, classical, lattice-based, or secret-shared), how each operator is implemented, and how long versions, logs, and backups are kept, and it seeks the cheapest cross-version secure design, a combinatorial problem like fragmentation under confidentiality constraints~\cite{aggarwal2005two,ciriani2010combining} and of the kind that physical design advisors already solve.
In the running example, the planner picks a post-quantum join for \texttt{ssn}, pushes the filters below it to keep its input small, re-wraps the backup keys with ML-KEM, and keeps today's protocols for short-horizon logistics queries.
At larger scale, labeling the identifying columns of TPC-H's \textsc{customer} and \textsc{supplier} tables \tierL puts under 1\% of the data and 7 of the 22 queries on the post-quantum path, and in six of those the server never computes on them~\cite{tpch}.

Migration takes years, so the system must also order it.
Following Mosca's inequality, it migrates first the data whose horizon plus the time to migrate it reaches furthest past the planning date, with the retained versions that hold it, and every revision of the Q-day estimate can reorder this queue.

\begin{figure}[t]
\centering
\begin{tikzpicture}[font=\scriptsize,
  box/.style={draw, rounded corners=2pt, align=center, inner sep=3pt},
  wide/.style={box, minimum width=0.96\columnwidth},
  third/.style={box, text width=0.27\columnwidth, minimum height=13mm},
  >=Latex]
\node[wide, fill=gray!12] (pol) at (0,0) {Declared policy: horizon $T(x)$, tolerated leakage, trust assumptions};
\node[third, anchor=north west] (cat) at ($(pol.south west)+(0,-0.35)$) {\textbf{Catalog}\\labels, lineage of artifacts, parameter-set ids};
\node[third, anchor=north] (opt) at ($(pol.south)+(0,-0.35)$) {\textbf{Horizon-aware optimizer}\\representations, operators, retention};
\node[third, anchor=north east] (reg) at ($(pol.south east)+(0,-0.35)$) {\textbf{Capability registry}\\assumption, lifetime, sizes, cost, leakage};
\node[wide, anchor=north] (exe) at ($(opt.south)+(0,-0.35)$) {Execution over mixed representations:\\plaintext \textbar\ classical \textbar\ lattice \textbar\ secret-shared \textbar\ enclave};
\node[wide, anchor=north, dashed] (mig) at ($(exe.south)+(0,-0.25)$) {\textbf{Migration scheduler}: re-wrap, re-encrypt, re-parameterize, retire copies};
\draw[->] (pol.south -| cat) -- (cat.north);
\draw[->] (pol.south -| opt) -- (opt.north);
\draw[->] (cat) -- (opt);
\draw[->] (reg) -- (opt);
\draw[->] (opt) -- (exe);
\end{tikzpicture}
\caption{Architecture of a horizon-partitioned DBMS.}
\label{fig:blueprint}
\end{figure}
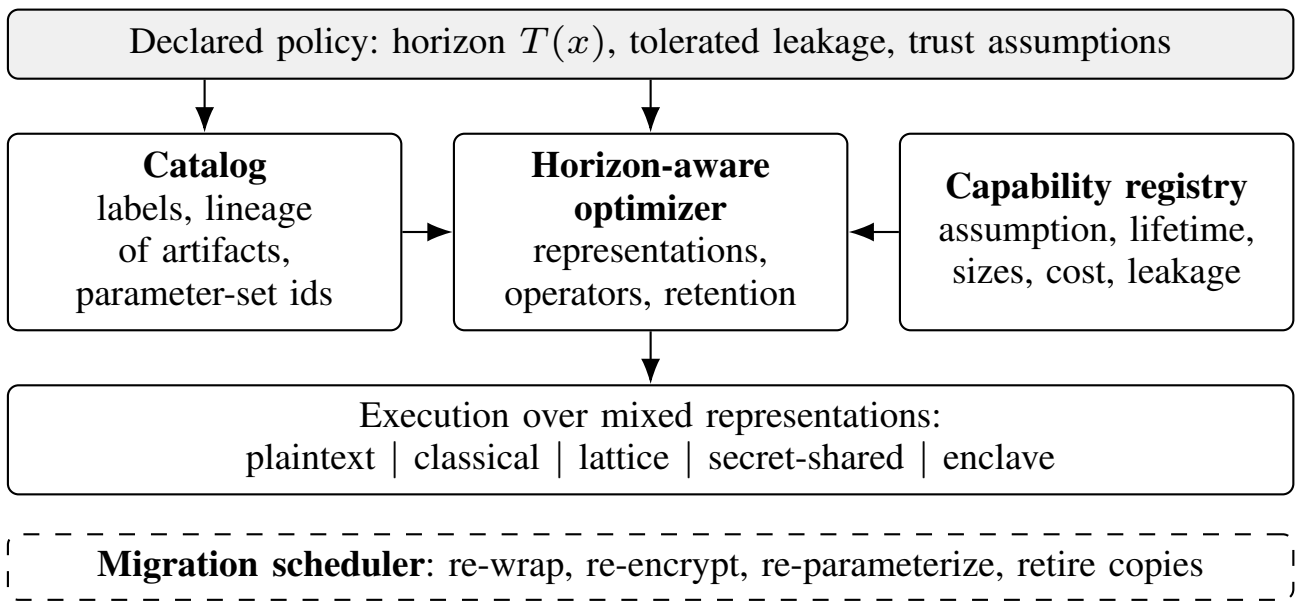

Figure~\ref{fig:blueprint} shows the components such a system needs.
Owners declare policy, namely horizons, tolerated leakage, and trust assumptions.
A \emph{catalog} stores labels and the lineage of every artifact, including transcripts, backups, and old snapshots, so that no derived object or old version goes unlabeled.
A \emph{capability registry} describes each mechanism by its assumption, estimated lifetime, sizes, costs, and leakage, which is the metadata a crypto-agile interface must expose.
A horizon-aware \emph{optimizer} reads both and chooses the partition, the representation of each part, and the operator implementations, and the execution layer runs the resulting plans over plaintext, classical and lattice-based encryption, secret sharing, and enclaves.
A \emph{migration scheduler} orders and carries out the migration by re-wrapping keys, re-encrypting retained versions, and retiring old copies.
In the running example, the catalog records that B's transcript and A's snapshots carry the labels of \texttt{ssn} and \texttt{diagnosis}, the registry records that the Diffie--Hellman join and RSA wrapping end at Q-day, the optimizer picks a post-quantum join, and the scheduler re-encrypts the snapshots before they can be harvested.
The goal is \emph{cryptographic independence}, by analogy with data independence, in which applications state how long data must stay secret and the system chooses and changes the cryptography beneath them, so the hospitals' SQL never changes.

\section{Open Questions for Migration}
\label{sec:agenda}

Migrating secure data management to post-quantum protection leaves open questions at every step, and many follow directly from what the microbenchmark found.

\smallskip
\noindent\textbf{Assessing exposure.}
No deployed system has been audited for what it reveals at Q-day.
Which relational MPC protocols stay secure after Q-day, and which become so when only their setup, such as base OTs and key agreement, is replaced~\cite{muellerquade2007longterm,unruh2013everlasting}?
Enclave key release must stay sound while the vendor's attestation chain is still classical.
Differential privacy computed under MPC or homomorphic encryption~\cite{mironov2009computational} fails once a harvested transcript reveals the un-noised inputs, and which deployed pipelines do so is unknown.
And crypto-shredding erases nothing if the ciphertext and its classically wrapped key were harvested, so which erasure obligations~\cite{chakraborty2023data,chakraborty2025meaningful,chakraborty2026inference} a system can still meet is open.

\smallskip
\noindent\textbf{Deciding what to protect.}
Horizons have to come from somewhere, yet retention rules and regulations state them only in part.
Where they do, the spread is wide, from 18 months for patent applications~\cite{uspto_mpep1120} to 50 years after death for health data~\cite{hhs_decedents}, and retention periods, which say how long data must be kept, do not say how long it must stay secret.
Checking cross-version security needs tractable classes of evolution rules, such as temporal dependencies~\cite{jensen1996extending} and bounded-history constraints~\cite{chomicki1995efficient}, and a probabilistic counterpart for statistical patterns.
Schema design needs a horizon-aware normal form that extends secure normal form~\cite{zhang2024secure} to horizons and versions.

\keypoint{Anchor: Horizon-partitioned query processing.}{Build a system with labels and their propagation, a check of what readable data reveals across attributes and versions, and the physical design problem. The objective is to minimize the share of workload cost spent on post-quantum protection, relative to migrating everything, while keeping the system cross-version secure.}

\smallskip
\noindent\textbf{Redesigning what has no drop-in replacement.}
Several operators have no practical post-quantum counterpart, among them private joins on commuting Diffie--Hellman blinding~\cite{ion2020deploying}, joins that re-key columns with key-homomorphic functions, whose lattice versions are approximate and larger~\cite{boneh2013key}, non-interactive key agreement, pairing-based proofs of verifiable databases, and aggregate signatures in outsourced databases and blockchains.
Each needs a redesign that keeps its leakage at practical cost, or an account of what leakage the cost buys.

\keypoint{Anchor: Post-quantum private join-and-aggregate.}{Design the running example's join-and-aggregate so that its retained transcript reveals nothing \tierL at Q-day, with a planner that chooses among KEM-based, OT-based, HE-based~\cite{chen2017fast}, and secret-shared protocols by set sizes, selectivity, and bandwidth. The objective is to minimize end-to-end cost while keeping the retained transcript safe at Q-day.}

\noindent Use cases with a public-key operation per data item need new constructions, such as additive encryption that stays compact for a single reading, where BFV spends 414\,KB, and layouts for kilobyte signatures through batching, aggregation, or Merkle structures, with evidence re-anchored before Q-day at the volume of a database.
The substitutes that exist change the system around them.
Packing makes 8{,}192 rows the unit of storage and update, so optimizers need cost models for packed ciphertexts, and slot layout, deletion by masking, and row-level access control become physical design problems.
Decryption-failure and noise-flooding budgets must hold across a long-running workload for \cpad security at database scale.
And since FHE and PSI have no hybrid form, the most durable data needs a hedge against lattice assumptions, such as secret sharing, whose non-collusion assumption a planner should be able to price.

\smallskip
\noindent\textbf{Executing the migration.}
Re-wrapping a data key under ML-KEM is cheap but protects only against future thieves, re-keying still misses harvested copies, and moving lattice ciphertexts to a larger ring amounts to bootstrapping, which no DBMS yet runs as background maintenance.
While representations coexist, the catalog must record the algorithm, parameters, key, and packing of every unit, and online migration by dual writes, backfill, and cutover is only as secure as the weakest copy that survives it.
Federated parties migrate at different times while a shared join key must move for all of them together, which calls for downgrade-resistant capability negotiation.
Since nobody knows when Q-day comes, migration must be ordered and reordered under uncertainty.

\smallskip
\noindent\textbf{Evaluating progress.}
A shared benchmark needs horizon-labeled schemas, accounting for every retained artifact, and reporting against the classical parameters in use across time, storage, and bytes moved.

\section{Anticipated Objections}
\label{sec:objections}

\noindent\textbf{``If post-quantum can be faster, why not switch everything now?''}
Where post-quantum protection costs no more and replaces a classical scheme directly, switching is under way.
Elsewhere, larger signatures and ciphertexts, hybrid schemes that pay for both while lattice assumptions mature, and operators that must be redesigned hold systems back.

\smallskip
\noindent\textbf{``Post-quantum TLS and AES-256 at rest are enough.''}
For a database that only encrypts in transit and at rest, under symmetric or post-quantum-wrapped keys, we agree.
The thesis applies wherever a system computes on protected data or wraps keys under public keys, as data clean rooms, confidential computing, and client-side encryption all do.

\smallskip
\noindent\textbf{``Use FHE for everything; it is already lattice-based.''}
That pays the price of computing without leakage on data that does not need it.
\hethreedb evaluates a TPC-H query over a 16-bit, 10K-row table in 241 seconds~\cite{bian2023he3db} and a successor reports amortized relational queries under 3 seconds on 48 cores~\cite{bian2025engorgio}, while MONOMI runs TPC-H at a median $1.24\times$ of plaintext~\cite{tu2013processing}, a gap that would exist even if quantum computers were impossible.
FHE for everything also stakes all long-horizon data on one assumption family and leaves release, key distribution, and multi-party trust unaddressed.

\smallskip
\noindent\textbf{``Property-preserving encryption is broken by inference anyway.''}
Leakage and quantum exposure are separate failures with separate fixes.
Horizon security is stated relative to what a system reveals because a migration is correct only if it adds no leakage and the remaining leakage is stable at Q-day.

\smallskip
\noindent\textbf{``Q-day is far away.''}
The horizon framework needs no date.
It makes the bet explicit, per item, and lets owners place it.

\section{Conclusion}
\label{sec:conclusion}
The quantum transition reaches databases long before Q-day, because data harvested under classical protection today stays exposed.
Post-quantum protection costs mostly bytes where one party holds the keys, and bytes, time, and redesign where a use case needs public-key structure.
Databases will therefore run mixed deployments for years, in which classically protected data reveals what post-quantum schemes protect.
Owners should declare how long data must stay secret, and the system should carry each horizon through derived data and versions and migrate protection at least cost, so that applications keep their SQL while the cryptography beneath them changes.
Reaching this cryptographic independence raises open questions at every migration step for the community to explore.

\noindent\textbf{AI Acknowledgment.}
We used Claude Opus 5.5 and OpenAI GPT-6.2 Sol to assist with manuscript editing, code development, and debugging. All AI-assisted outputs were reviewed and validated by the authors, who take full responsibility for the content and results of this work.

\bibliographystyle{IEEEtran}
\bibliography{references}

\end{document}

%% file: figures/fig_primitives.tex
\begin{tikzpicture}[baseline=(current bounding box.north)]
\begin{axis}[
  xmode=log, y dir=reverse, scale only axis,
  width=0.25\textwidth, height=8.0cm, xmin=1e-06, xmax=1000,
  ymin=-0.6, ymax=22.6, ytick={0,...,22}, yticklabels={{\textbf{ML-KEM-768, key exchange}},{Handshake vs X25519},{Handshake vs ECDH P-256},{\textbf{ML-KEM-768 vs RSA-2048}},{Wrap a key},{Unwrap a key},{\textbf{ML-DSA vs ECDSA P-256}},{ML-DSA-44, sign},{ML-DSA-44, verify},{ML-DSA-65, sign},{ML-DSA-65, verify},{\textbf{AES-256 vs AES-128}},{32\,B message},{1\,MB message},{\textbf{BFV vs Paillier-2048}},{Encrypt},{Add},{Decrypt},{\textbf{BFV vs EC-ElGamal}},{Encrypt},{Add},{Decrypt, sum $<2^{16}$},{Decrypt, sum $<2^{32}$}},
  xtick={1e-6,1e-3,1e0,1e3}, xticklabels={$10^{-6}$,$10^{-3}$,1,$10^{3}$},
  tick label style={font=\scriptsize}, label style={font=\scriptsize}, yticklabel style={inner sep=2pt},
  major y tick style={draw=none}, xlabel={Time, post-quantum $\div$ classical}, xmajorgrids, grid style={gray!25}, clip=false,
  extra x ticks={1}, extra x tick labels={}, extra x tick style={grid=major, major grid style={black, line width=0.5pt}},
]
\addplot[draw=none] coordinates {(1,0)};
\filldraw[fill=orange!75!black, draw=orange!40!black, line width=0.2pt] (axis cs:1,0.7245) rectangle (axis cs:1.36088,1.2755);
\node[font=\tiny, anchor=west, inner sep=2.5pt] at (axis cs:1.36088,1.0000) {1.4$\times$};
\filldraw[fill=orange!75!black, draw=orange!40!black, line width=0.2pt] (axis cs:1,1.7245) rectangle (axis cs:1.11893,2.2755);
\node[font=\tiny, anchor=west, inner sep=2.5pt] at (axis cs:1.11893,2.0000) {1.1$\times$};
\draw[gray!50] ({rel axis cs:0,0} |- {axis cs:1,2.5}) -- ({rel axis cs:1,0} |- {axis cs:1,2.5});
\filldraw[fill=teal!55, draw=teal!40!black, line width=0.2pt] (axis cs:1,3.7245) rectangle (axis cs:0.909331,4.2755);
\node[font=\tiny, anchor=east, inner sep=2.5pt] at (axis cs:0.909331,4.0000) {1.1$\times$};
\filldraw[fill=teal!55, draw=teal!40!black, line width=0.2pt] (axis cs:1,4.7245) rectangle (axis cs:0.094307,5.2755);
\node[font=\tiny, anchor=east, inner sep=2.5pt] at (axis cs:0.094307,5.0000) {11$\times$};
\draw[gray!50] ({rel axis cs:0,0} |- {axis cs:1,5.5}) -- ({rel axis cs:1,0} |- {axis cs:1,5.5});
\filldraw[fill=orange!75!black, draw=orange!40!black, line width=0.2pt] (axis cs:1,6.7245) rectangle (axis cs:23.6756,7.2755);
\node[font=\tiny, anchor=west, inner sep=2.5pt] at (axis cs:23.6756,7.0000) {24$\times$};
\filldraw[fill=orange!75!black, draw=orange!40!black, line width=0.2pt] (axis cs:1,7.7245) rectangle (axis cs:1.33173,8.2755);
\node[font=\tiny, anchor=west, inner sep=2.5pt] at (axis cs:1.33173,8.0000) {1.3$\times$};
\filldraw[fill=orange!75!black, draw=orange!40!black, line width=0.2pt] (axis cs:1,8.7245) rectangle (axis cs:35.692,9.2755);
\node[font=\tiny, anchor=west, inner sep=2.5pt] at (axis cs:35.692,9.0000) {36$\times$};
\filldraw[fill=orange!75!black, draw=orange!40!black, line width=0.2pt] (axis cs:1,9.7245) rectangle (axis cs:2.16087,10.2755);
\node[font=\tiny, anchor=west, inner sep=2.5pt] at (axis cs:2.16087,10.0000) {2.2$\times$};
\draw[gray!50] ({rel axis cs:0,0} |- {axis cs:1,10.5}) -- ({rel axis cs:1,0} |- {axis cs:1,10.5});
\filldraw[fill=orange!75!black, draw=orange!40!black, line width=0.2pt] (axis cs:1,11.7245) rectangle (axis cs:1.15634,12.2755);
\node[font=\tiny, anchor=west, inner sep=2.5pt] at (axis cs:1.15634,12.0000) {1.2$\times$};
\filldraw[fill=orange!75!black, draw=orange!40!black, line width=0.2pt] (axis cs:1,12.7245) rectangle (axis cs:1.04195,13.2755);
\node[font=\tiny, anchor=west, inner sep=2.5pt] at (axis cs:1.04195,13.0000) {1.0$\times$};
\draw[gray!50] ({rel axis cs:0,0} |- {axis cs:1,13.5}) -- ({rel axis cs:1,0} |- {axis cs:1,13.5});
\filldraw[fill=teal!55, draw=teal!40!black, line width=0.2pt] (axis cs:1,14.5563) rectangle (axis cs:0.412627,14.9507);
\node[font=\tiny, anchor=east, inner sep=2.5pt] at (axis cs:0.412627,14.7535) {2.4$\times$};
\filldraw[draw=teal!45!black, fill=teal!12, densely dashed, line width=0.45pt] (axis cs:1,15.0493) rectangle (axis cs:5.03695e-05,15.4437);
\node[font=\tiny, anchor=east, inner sep=2.5pt] at (axis cs:5.03695e-05,15.2465) {20{,}000$\times$};
\filldraw[fill=orange!75!black, draw=orange!40!black, line width=0.2pt] (axis cs:1,15.5563) rectangle (axis cs:7.34487,15.9507);
\node[font=\tiny, anchor=west, inner sep=2.5pt] at (axis cs:7.34487,15.7535) {7.3$\times$};
\filldraw[draw=teal!45!black, fill=teal!12, densely dashed, line width=0.45pt] (axis cs:1,16.0493) rectangle (axis cs:0.00089659,16.4437);
\node[font=\tiny, anchor=east, inner sep=2.5pt] at (axis cs:0.00089659,16.2465) {1{,}100$\times$};
\filldraw[fill=teal!55, draw=teal!40!black, line width=0.2pt] (axis cs:1,16.7245) rectangle (axis cs:0.461845,17.2755);
\node[font=\tiny, anchor=east, inner sep=2.5pt] at (axis cs:0.461845,17.0000) {2.2$\times$};
\draw[gray!50] ({rel axis cs:0,0} |- {axis cs:1,17.5}) -- ({rel axis cs:1,0} |- {axis cs:1,17.5});
\filldraw[fill=orange!75!black, draw=orange!40!black, line width=0.2pt] (axis cs:1,18.5563) rectangle (axis cs:23.0802,18.9507);
\node[font=\tiny, anchor=west, inner sep=2.5pt] at (axis cs:23.0802,18.7535) {23$\times$};
\filldraw[draw=teal!45!black, fill=teal!12, densely dashed, line width=0.45pt] (axis cs:1,19.0493) rectangle (axis cs:0.00281741,19.4437);
\node[font=\tiny, anchor=east, inner sep=2.5pt] at (axis cs:0.00281741,19.2465) {350$\times$};
\filldraw[fill=orange!75!black, draw=orange!40!black, line width=0.2pt] (axis cs:1,19.5563) rectangle (axis cs:24.198,19.9507);
\node[font=\tiny, anchor=west, inner sep=2.5pt] at (axis cs:24.198,19.7535) {24$\times$};
\filldraw[draw=teal!45!black, fill=teal!12, densely dashed, line width=0.45pt] (axis cs:1,20.0493) rectangle (axis cs:0.00295385,20.4437);
\node[font=\tiny, anchor=east, inner sep=2.5pt] at (axis cs:0.00295385,20.2465) {340$\times$};
\filldraw[fill=orange!75!black, draw=orange!40!black, line width=0.2pt] (axis cs:1,20.7245) rectangle (axis cs:12.5808,21.2755);
\node[font=\tiny, anchor=west, inner sep=2.5pt] at (axis cs:12.5808,21.0000) {13$\times$};
\filldraw[fill=teal!55, draw=teal!40!black, line width=0.2pt] (axis cs:1,21.7245) rectangle (axis cs:0.0522002,22.2755);
\node[font=\tiny, anchor=east, inner sep=2.5pt] at (axis cs:0.0522002,22.0000) {19$\times$};
\end{axis}
\end{tikzpicture}\hspace{2em}
\begin{tikzpicture}[baseline=(current bounding box.north)]
\begin{axis}[
  xmode=log, y dir=reverse, scale only axis,
  width=0.22\textwidth, height=8.0cm, xmin=0.0001, xmax=1e+07,
  ymin=-0.6, ymax=11.6, ytick={0,...,11}, yticklabels={{\textbf{ML-KEM-768}},{Handshake vs X25519},{Handshake vs ECDH P-256},{Wrapped key vs RSA-2048},{\textbf{ML-DSA vs ECDSA P-256}},{ML-DSA-44 signature},{ML-DSA-65 signature},{\textbf{AES-256 vs AES-128}},{Ciphertext},{\textbf{BFV, per value}},{vs Paillier-2048},{vs EC-ElGamal}},
  xtick={1e-3,1e0,1e3,1e6}, xticklabels={$10^{-3}$,1,$10^{3}$,$10^{6}$},
  tick label style={font=\scriptsize}, label style={font=\scriptsize}, yticklabel style={inner sep=2pt},
  major y tick style={draw=none}, xlabel={Bytes, post-quantum $\div$ classical}, xmajorgrids, grid style={gray!25}, clip=false,
  extra x ticks={1}, extra x tick labels={}, extra x tick style={grid=major, major grid style={black, line width=0.5pt}},
]
\addplot[draw=none] coordinates {(1,0)};
\filldraw[fill=orange!75!black, draw=orange!40!black, line width=0.2pt] (axis cs:1,0.8551) rectangle (axis cs:35.5,1.1449);
\node[font=\tiny, anchor=west, inner sep=2.5pt] at (axis cs:35.5,1.0000) {36$\times$ (64\,B$\to$2.3\,KB)};
\filldraw[fill=orange!75!black, draw=orange!40!black, line width=0.2pt] (axis cs:1,1.8551) rectangle (axis cs:17.75,2.1449);
\node[font=\tiny, anchor=west, inner sep=2.5pt] at (axis cs:17.75,2.0000) {18$\times$ (128\,B$\to$2.3\,KB)};
\filldraw[fill=orange!75!black, draw=orange!40!black, line width=0.2pt] (axis cs:1,2.8551) rectangle (axis cs:4.25,3.1449);
\node[font=\tiny, anchor=west, inner sep=2.5pt] at (axis cs:4.25,3.0000) {4.2$\times$ (256\,B$\to$1.1\,KB)};
\draw[gray!50] ({rel axis cs:0,0} |- {axis cs:1,3.5}) -- ({rel axis cs:1,0} |- {axis cs:1,3.5});
\filldraw[fill=orange!75!black, draw=orange!40!black, line width=0.2pt] (axis cs:1,4.8551) rectangle (axis cs:37.8125,5.1449);
\node[font=\tiny, anchor=west, inner sep=2.5pt] at (axis cs:37.8125,5.0000) {38$\times$ (64\,B$\to$2.4\,KB)};
\filldraw[fill=orange!75!black, draw=orange!40!black, line width=0.2pt] (axis cs:1,5.8551) rectangle (axis cs:51.7031,6.1449);
\node[font=\tiny, anchor=west, inner sep=2.5pt] at (axis cs:51.7031,6.0000) {52$\times$ (64\,B$\to$3.3\,KB)};
\draw[gray!50] ({rel axis cs:0,0} |- {axis cs:1,6.5}) -- ({rel axis cs:1,0} |- {axis cs:1,6.5});
\filldraw[fill=orange!75!black, draw=orange!40!black, line width=0.2pt] (axis cs:1,7.8551) rectangle (axis cs:1,8.1449);
\node[font=\tiny, anchor=west, inner sep=2.5pt] at (axis cs:1,8.0000) {1.0$\times$};
\draw[gray!50] ({rel axis cs:0,0} |- {axis cs:1,8.5}) -- ({rel axis cs:1,0} |- {axis cs:1,8.5});
\filldraw[fill=orange!75!black, draw=orange!40!black, line width=0.2pt] (axis cs:1,9.7667) rectangle (axis cs:808,9.9741);
\node[font=\tiny, anchor=west, inner sep=2.5pt] at (axis cs:808,9.8704) {810$\times$ (512\,B$\to$414\,KB)};
\filldraw[draw=teal!45!black, fill=teal!12, densely dashed, line width=0.45pt] (axis cs:1,10.0259) rectangle (axis cs:0.0986328,10.2333);
\node[font=\tiny, anchor=east, inner sep=2.5pt] at (axis cs:0.0986328,10.1296) {10$\times$ ($\to$50\,B)};
\filldraw[fill=orange!75!black, draw=orange!40!black, line width=0.2pt] (axis cs:1,10.7667) rectangle (axis cs:6268.12,10.9741);
\node[font=\tiny, anchor=west, inner sep=2.5pt] at (axis cs:6268.12,10.8704) {6{,}300$\times$ (66\,B$\to$414\,KB)};
\filldraw[draw=teal!45!black, fill=teal!12, densely dashed, line width=0.45pt] (axis cs:1,11.0259) rectangle (axis cs:0.765152,11.2333);
\node[font=\tiny, anchor=east, inner sep=2.5pt] at (axis cs:0.765152,11.1296) {1.3$\times$ ($\to$50\,B)};
\end{axis}
\end{tikzpicture}

%% file: figures/fig_scaling.tex
\begin{tikzpicture}[baseline=(current bounding box.north)]
\begin{axis}[
  scale only axis, width=0.33\columnwidth, height=2.6cm, ymode=log,
  ymin=0.01, ymax=1000, xmin=0.6, xmax=4.4, xtick={1,2,3,4}, xticklabels={112,128,192,256},
  tick label style={font=\scriptsize}, label style={font=\scriptsize}, title style={font=\scriptsize\bfseries},
  title={Key unwrap}, ylabel={relative to RSA-2048}, ylabel shift=-3pt,
  xlabel={Classical security (bits)}, ymajorgrids, grid style={gray!25},
  legend style={font=\tiny, draw=none, fill=white, fill opacity=0.85, text opacity=1, inner sep=1pt, row sep=-2pt,at={(0.03,0.97)}, anchor=north west},
  legend cell align=left, x tick label style={rotate=0},
]
\addplot[black, mark=*, line width=0.7pt, mark size=1.6pt] coordinates {(1,1) (2,2.62571) (3,114.673)};
\addlegendentry{RSA}
\addplot[blue!65!black, dashed, mark=diamond*, line width=0.7pt, mark size=1.6pt] coordinates {(3,0.094307) (4,0.125412)};
\addlegendentry{ML-KEM}
\end{axis}
\end{tikzpicture}\hfill
\begin{tikzpicture}[baseline=(current bounding box.north)]
\begin{axis}[
  scale only axis, width=0.33\columnwidth, height=2.6cm, ymode=log,
  ymin=0.1, ymax=100, xmin=0.6, xmax=4.4, xtick={1,2,3,4}, xticklabels={112,128,192,256},
  tick label style={font=\scriptsize}, label style={font=\scriptsize}, title style={font=\scriptsize\bfseries},
  title={Signing}, ylabel={relative to ECDSA P-256}, ylabel shift=-3pt,
  xlabel={Classical security (bits)}, ymajorgrids, grid style={gray!25},
  legend style={font=\tiny, draw=none, fill=white, fill opacity=0.85, text opacity=1, inner sep=1pt, row sep=-2pt,at={(0.98,0.03)}, anchor=south east},
  legend cell align=left, x tick label style={rotate=0},
]
\addplot[black, mark=*, line width=0.7pt, mark size=1.6pt] coordinates {(2,1) (3,6.4742) (4,10.1522)};
\addlegendentry{ECDSA}
\addplot[blue!65!black, dashed, mark=diamond*, line width=0.7pt, mark size=1.6pt] coordinates {(2,23.6756) (3,35.692) (4,42.9095)};
\addlegendentry{ML-DSA}
\end{axis}
\end{tikzpicture}

%% file: figures/fig_micro.tex
\begin{tikzpicture}
\begin{axis}[
  ybar=0.4pt, ymode=log, log origin=infty, width=0.33\textwidth, height=2.6cm,
  scale only axis,
  bar width=3.5pt, enlarge x limits=0.12, ymin=0.0001, ymax=100,
  symbolic x coords={eq_ingest,eq_select,ord_ingest,ord_select,join_ingest,join_adjust,join_run}, xtick=data,
  xticklabels={DET\\ingest,Eq.\\select,OPE\\ingest,Range\\select,Join\\ingest$^\ddagger$,Adjust,Join$^\ddagger$},
  tick label style={font=\scriptsize}, label style={font=\scriptsize},
  xticklabel style={align=center, inner sep=1pt},
  ylabel={Time (s)}, ylabel shift=-3pt, ymajorgrids, grid style={gray!25}, axis x line*=bottom,
  legend style={font=\scriptsize, draw=none, fill=none, legend columns=-1, /tikz/every even column/.append style={column sep=4pt}},
  legend image code/.code={\draw[#1] (0cm,-0.08cm) rectangle (0.22cm,0.12cm);}, legend cell align=left,
  legend to name=onionleg,
]
\addplot[fill=black!60, draw=black!80, line width=0.2pt] coordinates {(eq_ingest,0.0616215) (eq_select,0.000887615) (ord_ingest,1.34278) (ord_select,0.00169965) (join_ingest,7.70066) (join_adjust,19.8237) (join_run,0.0869211)};
\addplot[fill=blue!65!black, draw=blue!30!black, line width=0.2pt] coordinates {(eq_ingest,0.063079) (eq_select,0.000909043) (ord_ingest,1.29093) (ord_select,0.00167734) (join_ingest,0.0121706) (join_run,0.0855624)};
\legend{{CryptDB (non-PQ)},{Post-quantum}}
\end{axis}
\end{tikzpicture}\hfill
\begin{tikzpicture}
\begin{axis}[
  ybar=0.4pt, ymode=log, log origin=infty, width=0.23\textwidth, height=2.6cm,
  scale only axis,
  bar width=2.6pt, enlarge x limits=0.12, ymin=1e-06, ymax=10000,
  symbolic x coords={ingest,sum,filter,groupby,update}, xtick=data,
  xticklabels={Ingest$^\dagger$,SUM,Filter\\1\%,GROUP\\BY,Update},
  tick label style={font=\scriptsize}, label style={font=\scriptsize},
  xticklabel style={align=center, inner sep=1pt},
  ylabel={Time (s)}, ylabel shift=-3pt, ymajorgrids, grid style={gray!25}, axis x line*=bottom,
  legend style={font=\scriptsize, draw=none, fill=none, legend columns=3, /tikz/every even column/.append style={column sep=4pt}},
  legend image code/.code={\draw[#1] (0cm,-0.08cm) rectangle (0.22cm,0.12cm);}, legend cell align=left,
  legend to name=homleg,
]
\addplot[fill=black!60, draw=black!80, line width=0.2pt] coordinates {(ingest,5729.76) (sum,5.77622) (filter,0.062996) (groupby,6.06324) (update,0.00572976)};
\addplot[fill=blue!65!black, draw=blue!30!black, line width=0.2pt] coordinates {(ingest,2228.09) (sum,40.578) (filter,0.407064) (groupby,40.6597) (update,0.00222809)};
\addplot[fill=blue!10, draw=blue!60!black, densely dashed, line width=0.2pt] coordinates {(ingest,0.313039) (sum,0.0149863) (filter,0.176489) (groupby,11.659) (update,0.00238381)};
\addplot[fill=blue!32, draw=blue!50!black, densely dashed, line width=0.2pt] coordinates {(groupby,0.155546)};
\addplot[fill=teal!55, draw=teal!40!black, line width=0.2pt] coordinates {(ingest,0.0274476) (sum,0.0161504) (filter,0.0021219) (groupby,0.179039) (update,7.69479e-06)};
\addlegendimage{legend image code/.code={\draw[black, line width=1.4pt] (0cm,0.02cm) -- (0.22cm,0.02cm);}}
\legend{{Paillier, CryptDB (non-PQ)},{BFV, one value per ct.$^\dagger$ (PQ)},{BFV, packed (PQ)},{BFV, packed, client grouping (PQ)},{ASHE, AES-256 (PQ)},{Plaintext (bytes)}}
\end{axis}
\end{tikzpicture}\hfill
\begin{tikzpicture}
\begin{axis}[
  ybar=0.4pt, ymode=log, log origin=infty, width=0.23\textwidth, height=2.6cm,
  scale only axis,
  bar width=2.6pt, enlarge x limits=0.12, ymin=1, ymax=1e+12,
  symbolic x coords={ingest,sum,filter,groupby,update}, xtick=data,
  xticklabels={Stored\\column,SUM,Filter\\1\%,GROUP\\BY,Update},
  tick label style={font=\scriptsize}, label style={font=\scriptsize},
  xticklabel style={align=center, inner sep=1pt},
  ylabel={Bytes}, ylabel shift=-3pt, ymajorgrids, grid style={gray!25}, axis x line*=bottom,
  legend style={font=\scriptsize, draw=none, fill=none, legend columns=-1, /tikz/every even column/.append style={column sep=4pt}},
  legend image code/.code={\draw[#1] (0cm,-0.08cm) rectangle (0.22cm,0.12cm);}, legend cell align=left,
]
\addplot[fill=black!60, draw=black!80, line width=0.2pt] coordinates {(ingest,5.12e+08) (sum,512) (filter,512) (groupby,32768) (update,512)};
\addplot[fill=blue!65!black, draw=blue!30!black, line width=0.2pt] coordinates {(ingest,4.13696e+11) (sum,413696) (filter,413696) (groupby,2.64765e+07) (update,413696)};
\addplot[fill=blue!10, draw=blue!60!black, densely dashed, line width=0.2pt] coordinates {(ingest,5.08846e+07) (sum,413696) (filter,413696) (groupby,2.64765e+07) (update,413696)};
\addplot[fill=blue!32, draw=blue!50!black, densely dashed, line width=0.2pt] coordinates {(groupby,5.08846e+07)};
\addplot[fill=teal!55, draw=teal!40!black, line width=0.2pt] coordinates {(ingest,8e+06) (sum,12) (filter,22585) (groupby,2.10225e+06) (update,8)};
\addplot[only marks, mark=-, mark size=6pt, line width=1.4pt, black, bar shift=0pt, forget plot] coordinates {(ingest,8e+06) (sum,8) (filter,8) (groupby,512) (update,8)};
\end{axis}
\end{tikzpicture}

\smallskip
\pgfplotslegendfromname{onionleg}\hfill\pgfplotslegendfromname{homleg}

%% file: figures/fig_tpch.tex
\begin{tikzpicture}
\begin{axis}[
  ybar=0.4pt, ymode=log, log origin=infty, width=\columnwidth, height=3.5cm,
  bar width=3pt, enlarge x limits=0.12, ymin=0.001, ymax=1000,
  symbolic x coords={Q1,Q3,Q5,Q6,Q10}, xtick=data,
  xticklabels={Q1,Q3$^\ddagger$,Q5,Q6,Q10$^\ddagger$},
  tick label style={font=\scriptsize}, label style={font=\scriptsize},
  xticklabel style={align=center, inner sep=1pt},
  ylabel={Without transfer (s)}, ylabel shift=-3pt, ymajorgrids, grid style={gray!25}, axis x line*=bottom,
  legend style={font=\scriptsize, draw=none, fill=none, legend columns=2, /tikz/every even column/.append style={column sep=4pt}},
  legend image code/.code={\draw[#1] (0cm,-0.08cm) rectangle (0.22cm,0.12cm);}, legend cell align=left,
  legend to name=tpchleg,
]
\addplot[fill=black!60, draw=black!80, line width=0.2pt, bar shift=-6.80pt] coordinates {(Q1,18.1489) (Q3,3.09726) (Q5,0.0337263) (Q6,0.0770615) (Q10,10.9153)};
\addplot[fill=blue!65!black, draw=blue!30!black, line width=0.2pt, bar shift=-3.40pt] coordinates {(Q1,120.167) (Q3,1.6154) (Q5,0.0467048) (Q6,0.476521) (Q10,5.48746)};
\addplot[fill=blue!10, draw=blue!60!black, densely dashed, line width=0.2pt, bar shift=0.00pt] coordinates {(Q1,1.17989) (Q3,3.22058) (Q5,0.418793) (Q6,0.114379) (Q10,12.476)};
\addplot[fill=blue!32, draw=blue!50!black, densely dashed, line width=0.2pt, bar shift=3.40pt] coordinates {(Q1,0.68293) (Q3,0.128505) (Q5,0.10665) (Q6,0.0996022) (Q10,0.114517)};
\addplot[fill=teal!55, draw=teal!40!black, line width=0.2pt, bar shift=6.80pt] coordinates {(Q1,0.263185) (Q3,0.03289) (Q5,0.0166315) (Q6,0.00805899) (Q10,0.0170384)};
\addplot[only marks, mark=-, mark size=6pt, line width=1.4pt, black, bar shift=0pt, legend image code/.code={\draw[black, line width=1.4pt] (0cm,0.02cm) -- (0.22cm,0.02cm);}] coordinates {(Q1,0.203725) (Q3,0.0332195) (Q5,0.0163184) (Q6,0.00644167) (Q10,0.0153167)};
\addlegendimage{fill=white, draw=black!60, line width=0.2pt, postaction={pattern=north east lines, pattern color=black!60}}
\legend{{CryptDB, Paillier (non-PQ)},{BFV, one value per ct.$^\ddagger$ (PQ)},{BFV, packed (PQ)},{BFV, packed, client grouping (PQ)},{ASHE (PQ)},{Relational part on DET/OPE (all)},{Transfer to client at 100\,Mbps}}
\end{axis}
\end{tikzpicture}

\begin{tikzpicture}
\begin{axis}[
  ybar=0.4pt, ymode=log, log origin=infty, width=\columnwidth, height=3.1cm,
  bar width=3pt, enlarge x limits=0.12, ymin=0.001, ymax=1000,
  symbolic x coords={Q1,Q3,Q5,Q6,Q10}, xtick=data,
  xticklabels={Q1,Q3$^\ddagger$,Q5,Q6,Q10$^\ddagger$},
  tick label style={font=\scriptsize}, label style={font=\scriptsize},
  xticklabel style={align=center, inner sep=1pt},
  ylabel={With transfer (s)}, ylabel shift=-3pt, ymajorgrids, grid style={gray!25}, axis x line*=bottom,
  legend style={font=\scriptsize, draw=none, fill=none, legend columns=-1, /tikz/every even column/.append style={column sep=4pt}},
  legend image code/.code={\draw[#1] (0cm,-0.08cm) rectangle (0.22cm,0.12cm);}, legend cell align=left,
]
\addplot[fill=black!60, draw=black!80, line width=0.2pt, bar shift=-6.80pt, forget plot, postaction={pattern=north east lines, pattern color=white}] coordinates {(Q1,18.1498) (Q3,3.1435) (Q5,0.0339375) (Q6,0.0771025) (Q10,11.0734)};
\addplot[fill=blue!65!black, draw=blue!30!black, line width=0.2pt, bar shift=-3.40pt, forget plot, postaction={pattern=north east lines, pattern color=white}] coordinates {(Q1,120.829) (Q3,38.9474) (Q5,0.21219) (Q6,0.509617) (Q10,133.27)};
\addplot[fill=blue!10, draw=blue!60!black, densely dashed, line width=0.2pt, bar shift=0.00pt, forget plot, postaction={pattern=north east lines, pattern color=blue!60!black}] coordinates {(Q1,1.84181) (Q3,40.5525) (Q5,0.584277) (Q6,0.147475) (Q10,140.258)};
\addplot[fill=blue!32, draw=blue!50!black, densely dashed, line width=0.2pt, bar shift=3.40pt, forget plot, postaction={pattern=north east lines, pattern color=blue!60!black}] coordinates {(Q1,12.9283) (Q3,2.57762) (Q5,2.52264) (Q6,2.54868) (Q10,2.56362)};
\addplot[fill=teal!55, draw=teal!40!black, line width=0.2pt, bar shift=6.80pt, forget plot, postaction={pattern=north east lines, pattern color=white}] coordinates {(Q1,0.281895) (Q3,0.0340662) (Q5,0.0167785) (Q6,0.00983891) (Q10,0.0214351)};
\addplot[fill=black!60, draw=black!80, line width=0.2pt, bar shift=-6.80pt] coordinates {(Q1,18.1489) (Q3,3.09726) (Q5,0.0337263) (Q6,0.0770615) (Q10,10.9153)};
\addplot[fill=blue!65!black, draw=blue!30!black, line width=0.2pt, bar shift=-3.40pt] coordinates {(Q1,120.167) (Q3,1.6154) (Q5,0.0467048) (Q6,0.476521) (Q10,5.48746)};
\addplot[fill=blue!10, draw=blue!60!black, densely dashed, line width=0.2pt, bar shift=0.00pt] coordinates {(Q1,1.17989) (Q3,3.22058) (Q5,0.418793) (Q6,0.114379) (Q10,12.476)};
\addplot[fill=blue!32, draw=blue!50!black, densely dashed, line width=0.2pt, bar shift=3.40pt] coordinates {(Q1,0.68293) (Q3,0.128505) (Q5,0.10665) (Q6,0.0996022) (Q10,0.114517)};
\addplot[fill=teal!55, draw=teal!40!black, line width=0.2pt, bar shift=6.80pt] coordinates {(Q1,0.263185) (Q3,0.03289) (Q5,0.0166315) (Q6,0.00805899) (Q10,0.0170384)};
\end{axis}
\end{tikzpicture}

{\setlength{\tabcolsep}{2pt}\pgfplotslegendfromname{tpchleg}}

%% file: figures/fig_pk.tex
\begin{minipage}[t]{0.31\textwidth}\centering
\begin{tikzpicture}[baseline=(current axis.south)]
\begin{axis}[
  xmode=log, ymode=log, log basis x=2, scale only axis, width=0.6\linewidth, height=2.5cm,
  xmin=0.8, xmax=10000, ymin=4, ymax=1e6, xtick={1,16,256,4096}, xticklabels={1,16,256,4096},
  tick label style={font=\scriptsize}, label style={font=\scriptsize},
  xlabel={Readings per writer message}, ylabel={Bytes per reading}, ylabel shift=-3pt,
  xlabel shift=-2pt, ymajorgrids, grid style={gray!25}, mark size=1.3pt,
  legend style={font=\scriptsize, draw=none, fill=none, legend columns=2,
    /tikz/every even column/.append style={column sep=3pt}}, legend cell align=left,
  legend to name=writersleg, title={(a) Many writers, one aggregator}, title style={font=\scriptsize\bfseries, yshift=-4pt},
]
\addplot[black!60, mark=square*] coordinates {(1,512) (4,512) (16,512) (64,512) (256,512) (1024,512) (4096,512) (8192,512)};
\addplot[black!60, densely dotted, mark=square] coordinates {(1,512) (4,128) (16,32) (64,16) (256,16) (1024,16) (4096,16) (8192,16)};
\addplot[black!40, mark=triangle*] coordinates {(1,66) (4,66) (16,66) (64,66) (256,66) (1024,66) (4096,66) (8192,66)};
\addplot[blue!65!black, thick, mark=*] coordinates {(1,413696) (4,103424) (16,25856) (64,6464) (256,1616) (1024,404) (4096,101) (8192,50.5)};
\addplot[teal!70!black, thick, dashed, mark=diamond*] coordinates {(1,1124) (4,287) (16,77.75) (64,25.4375) (256,12.3594) (1024,9.08984) (4096,8.27246) (8192,8.13623)};
\legend{{Paillier},{Paillier, packed},{EC-ElGamal (Talos)},{BFV (PQ)},{ML-KEM+AES (PQ)$^\S$}}
\end{axis}
\begin{axis}[
  scale only axis, width=0.6\linewidth, height=2.5cm, xmode=log, ymode=log, xmin=0.8, xmax=10000,
  ymin=3.2e-05, ymax=8, axis x line=none, axis y line*=right,
  ytick={1e-4,1e-2,1}, yticklabels={$10^{-4}$,$10^{-2}$,1},
  tick label style={font=\scriptsize}, label style={font=\scriptsize},
  ylabel={Seconds at 1\,Mbps}, ylabel shift=-3pt,
]
\addplot[draw=none] coordinates {(1,1)};
\end{axis}
\end{tikzpicture}

\smallskip
{\setlength{\tabcolsep}{2pt}\pgfplotslegendfromname{writersleg}}
\end{minipage}\hfill
\begin{minipage}[t]{0.39\textwidth}\centering
\begin{tikzpicture}[baseline=(current axis.south)]
\begin{axis}[
  ybar=0.4pt, ymode=log, log origin=infty, width=0.74\linewidth, height=2.5cm,
  scale only axis,
  bar width=2.8pt, enlarge x limits=0.12, ymin=0.01, ymax=1000,
  symbolic x coords={sign_seconds,verify_seconds,insert_seconds,db_bytes,scan_seconds,pg_total,pg_pages,pg_fetch}, xtick=data,
  xticklabels={Sign,Verify,Load,Size,Scan,Size,Pages,Fetch},
  tick label style={font=\scriptsize}, label style={font=\scriptsize},
  xticklabel style={align=center, inner sep=1pt},
  ylabel={Ratio to ECDSA P-256}, ylabel shift=-3pt, ymajorgrids, grid style={gray!25}, axis x line*=bottom,
  legend style={font=\scriptsize, draw=none, fill=none, legend columns=2, /tikz/every even column/.append style={column sep=4pt}},
  legend image code/.code={\draw[#1] (0cm,-0.08cm) rectangle (0.22cm,0.12cm);}, legend cell align=left,
  legend to name=ledgerleg,
  extra y ticks={1}, extra y tick labels={}, extra y tick style={grid=major, major grid style={black, densely dashed}}, title={(b) Signed tuples}, title style={font=\scriptsize\bfseries, yshift=-4pt}, xticklabel style={font=\tiny}, extra description/.code={\node[font=\tiny, anchor=north] at (rel axis cs:0.327,-0.2) {SQLite};\node[font=\tiny, anchor=north] at (rel axis cs:0.788,-0.2) {PostgreSQL};\draw[gray] (rel axis cs:0.615,0) -- (rel axis cs:0.615,1);},
]
\addplot[fill=black!20, draw=black!60, line width=0.2pt] coordinates {(sign_seconds,0.058637) (verify_seconds,0.0220351) (insert_seconds,0.96673) (db_bytes,0.78562) (scan_seconds,1.14189) (pg_total,0.840426) (pg_pages,0.823529) (pg_fetch,0.930671)};
\addplot[fill=blue!65!black, draw=blue!30!black, line width=0.2pt] coordinates {(sign_seconds,20.6683) (verify_seconds,1.39976) (insert_seconds,7.5964) (db_bytes,21.9741) (scan_seconds,11.5696) (pg_total,12.0465) (pg_pages,111.064) (pg_fetch,44.8473)};
\addplot[fill=blue!22, draw=blue!50!black, line width=0.2pt] coordinates {(sign_seconds,33.2672) (verify_seconds,2.05279) (insert_seconds,7.6296) (db_bytes,21.9741) (scan_seconds,14.4009) (pg_total,17.5884) (pg_pages,111.064) (pg_fetch,49.4888)};
\legend{{HMAC (shared key)},{ML-DSA-44 (PQ)},{ML-DSA-65 (PQ)}}
\end{axis}
\end{tikzpicture}

\smallskip
{\setlength{\tabcolsep}{2pt}\pgfplotslegendfromname{ledgerleg}}
\end{minipage}\hfill
\begin{minipage}[t]{0.28\textwidth}\centering
\begin{tikzpicture}[baseline=(current axis.south)]
\begin{axis}[
  ybar=0.4pt, ymode=log, log origin=infty, width=0.74\linewidth, height=2.5cm,
  scale only axis,
  bar width=4pt, enlarge x limits=0.12, ymin=0.1, ymax=10,
  symbolic x coords={wrap_seconds,unwrap_seconds,rotate_seconds,wrapped_bytes}, xtick=data,
  xticklabels={Wrap,Unwrap,Rotate,Size},
  tick label style={font=\scriptsize}, label style={font=\scriptsize},
  xticklabel style={align=center, inner sep=1pt},
  ylabel={Ratio to RSA-2048}, ylabel shift=-3pt, ymajorgrids, grid style={gray!25}, axis x line*=bottom,
  legend style={font=\scriptsize, draw=none, fill=none, legend columns=2, /tikz/every even column/.append style={column sep=4pt}},
  legend image code/.code={\draw[#1] (0cm,-0.08cm) rectangle (0.22cm,0.12cm);}, legend cell align=left,
  legend to name=keyleg,
  extra y ticks={1}, extra y tick labels={}, extra y tick style={grid=major, major grid style={black, densely dashed}}, title={(c) Key hierarchy}, title style={font=\scriptsize\bfseries, yshift=-4pt}, enlarge x limits=0.2,
]
\addplot[fill=black!20, draw=black!60, line width=0.2pt] coordinates {(wrap_seconds,2.90103) (unwrap_seconds,0.123043) (rotate_seconds,0.326322) (wrapped_bytes,0.28125)};
\addplot[fill=blue!65!black, draw=blue!30!black, line width=0.2pt] coordinates {(wrap_seconds,1.13027) (unwrap_seconds,0.110408) (rotate_seconds,0.188017) (wrapped_bytes,4.40625)};
\addplot[fill=blue!22, draw=blue!50!black, line width=0.2pt] coordinates {(wrap_seconds,3.87884) (unwrap_seconds,0.223273) (rotate_seconds,0.497254) (wrapped_bytes,4.53125)};
\legend{{X25519},{ML-KEM-768 (PQ)},{Hybrid (PQ)}}
\end{axis}
\end{tikzpicture}

\smallskip
{\setlength{\tabcolsep}{2pt}\pgfplotslegendfromname{keyleg}}
\end{minipage}